\documentclass[longauth]{aa}
\usepackage{natbib}
\usepackage{cu8_macros}
\usepackage{wasysym}

\usepackage[breaklinks=true]{hyperref} 
\usepackage{graphicx}
\usepackage{txfonts}
\hypersetup{colorlinks=true,linkcolor=blue,citecolor=blue,urlcolor=blue}

\usepackage[normalem]{ulem}

\begin{document}

\title{\gaia\ Data Release 4: The astrophysical parameters\thanks{This paper contains tables that are available only through the \gaia\ archive. 
}}
\titlerunning{{\it Gaia} DR4 astrophysical parameters}
\authorrunning{Creevey et al. }

\author{
O.L. Creevey\inst{1}
\and
R. Andrae\inst{2,3}
\and
N. Baudeau\inst{4}
\and
I. Bellas-Velidis\inst{5}
\and
L. Delchambre\inst{6}
\and
R. Drimmel\inst{7}
\and
M. Fouesneau\inst{2}
\and
Y. Fr\'{e}mat\inst{8}
\and
D. Garabato\inst{9,10}
\and
D. Hatzidimitriou\inst{11}
\and
U. Heiter\inst{12}
\and
S. Jamal\inst{2}
\and
A.C. Lanzafame\inst{13,14}
\and
E. Licata\inst{7}
\and
C. Ordenovic\inst{1}
\and
I. Oreshina-Slezak\inst{1}
\and
F. Pailler\inst{15}
\and
P.A. Palicio\inst{1,16,17}
\and
L. Pallas-Quintela\inst{9,10}
\and
A. Recio-Blanco\inst{1}
\and
C. Robin\inst{18}
\and
L.M. Sarro\inst{19}
\and
R. Sordo\inst{20}
\and
H. Zhao\inst{21}
\and
A. Abreu Aramburu\inst{22}
\and
M.A. \'{A}lvarez\inst{9,10}
\and
S. Baig\inst{23}
\and
C.A.L. Bailer-Jones\inst{2}
\and
J. Bakker\inst{24}
\and
A.  Barbier\inst{15}
\and
J. Bland-Hawthorn\inst{25}
\and
E. Bratsolis\inst{26}
\and
N. Brouillet\inst{27}
\and
R. Carballo\inst{28}
\and
L. Casamiquela\inst{29}
\and
A. Chiavassa\inst{1}
\and
W.J. Cooper\inst{23,7}
\and
N. Cristi-Cambiaso\inst{1,30}
\and
C. Dafonte\inst{9,10}
\and
P. de Laverny\inst{1}
\and
E.  Denis\inst{1}
\and
T.E. Dharmawardena\inst{2,31,32}
\and
F. Di Giacomo\inst{20}
\and
M. Dirk\inst{33,7}
\and
P. Garc\'{i}a-Lario\inst{24}
\and
A. Gomez\inst{9}
\and
G. Kordopatis\inst{1}
\and
A.J. Korn\inst{12}
\and
Y. Lebreton\inst{29,34}
\and
E. Livanou\inst{11}
\and
A. Lobel\inst{8}
\and
A. Lorca\inst{35}
\and
M. Manteiga\inst{9,10}
\and
C.P. Marcellino\inst{13}
\and
D.J. Marshall\inst{36}
\and
Sz. M\'{e}sz\'{a}ros\inst{37,38}
\and
N. Nardetto\inst{1}
\and
C. Navarrete\inst{1,39}
\and
X. P\'{e}rez-Couto\inst{9,10}
\and
B. Pichon\inst{1}
\and
E. Poggio\inst{7}
\and
R. Santove\~{n}a\inst{9,10}
\and
M. Schultheis\inst{1}
\and
A. Silvelo\inst{10}
\and
R.L. Smart\inst{7,23}
\and
C. Soubiran\inst{27}
\and
E. Spitoni\inst{40}
\and
T. Tepper-Garc\'{i}a\inst{25}
\and
F. Th\'{e}venin\inst{1}
\and
G. Torralba Elipe\inst{9,41,10}
\and
E. Trentin\inst{42}
\and
A. Ulla\inst{43,44}
\and
E. Utrilla\inst{45}
\and
A. Vallenari\inst{20}
\and
J. Zorec\inst{46}
}
\institute{
Universit\'{e} C\^{o}te d'Azur, Observatoire de la C\^{o}te d'Azur, CNRS, Laboratoire Lagrange, Bd de l'Observatoire, CS 34229, 06304 Nice Cedex 4, France
\and
Max Planck Institute for Astronomy, K\"{o}nigstuhl 17, 69117 Heidelberg, Germany
\and
Deutsches Zentrum f\"{u}r Astrophysik, Postplatz 1, 02826 G\"{o}rlitz, Germany
\and
Telespazio for CNES Centre Spatial de Toulouse, 18 avenue Edouard Belin, 31401 Toulouse Cedex 9, France
\and
National Observatory of Athens, I. Metaxa and Vas. Pavlou, Palaia Penteli, 15236 Athens, Greece
\and
Institut d'Astrophysique et de G\'{e}ophysique, Universit\'{e} de Li\`{e}ge, 19c, All\'{e}e du 6 Ao\^{u}t, B-4000 Li\`{e}ge, Belgium
\and
INAF - Osservatorio Astrofisico di Torino, via Osservatorio 20, 10025 Pino Torinese (TO), Italy
\and
Royal Observatory of Belgium, Ringlaan 3, 1180 Brussels, Belgium
\and
Universidade da Coru\~{n}a (UDC), Department of Computer Science and Information Technologies, Campus de Elvi\~{n}a s/n, 15071, A Coru\~{n}a, Galicia, Spain
\and
CIGUS CITIC, Centre for Information and Communications Technologies Research, Universidade da Coru\~{n}a, Campus de Elvi\~{n}a s/n, 15071 A Coru\~{n}a, Galicia, Spain
\and
Department of Physics, Section of Astrophysics, Astronomy and Mechanics, National and Kapodistrian University of Athens, University Campus Zografos, GR 15784, Athens, Greece
\and
Observational Astrophysics, Division of Astronomy and Space Physics, Department of Physics and Astronomy, Uppsala University, Box 524, 751 20 Uppsala, Sweden
\and
INAF - Osservatorio Astrofisico di Catania, via S. Sofia 78, 95123 Catania, Italy
\and
Dipartimento di Fisica e Astronomia "Ettore Majorana", Universit\`{a} di Catania, Via S. Sofia 64, 95123 Catania, Italy 
\and
CNES Centre Spatial de Toulouse, 18 avenue Edouard Belin, 31401 Toulouse Cedex 9, France
\and
IAC - Instituto de Astrofisica de Canarias, Via L\'{a}ctea s/n, 38200 La Laguna S.C., Tenerife, Spain
\and
Department of Astrophysics, University of La Laguna, Via L\'{a}ctea s/n, 38200 La Laguna S.C., Tenerife, Spain
\and
Thales Services for CNES Centre Spatial de Toulouse, 18 avenue Edouard Belin, 31401 Toulouse Cedex 9, France
\and
Dpto. de Inteligencia Artificial, UNED, c/ Juan del Rosal 16, 28040 Madrid, Spain
\and
INAF - Osservatorio astronomico di Padova, Vicolo Osservatorio 5, 35122 Padova, Italy
\and
Institute of Astronomy and Physics, Inner Mongolia University, Hohhot 010021, People's Republic of China
\and
Universidad Complutense de Madrid, Av. Complutense, s/n, Moncloa - Aravaca, 28040 Madrid, Spain
\and
Centre for Astrophysics Research, University of Hertfordshire, College Lane, AL10 9AB, Hatfield, United Kingdom
\and
European Space Agency (ESA), European Space Astronomy Centre (ESAC), Camino bajo del Castillo, s/n, 28692 Villanueva de la Ca\~{n}ada, 28692 Madrid, Spain
\and
Sydney Institute for Astronomy, School of Physics, University of Sydney, NSW 2006, Australia
\and
University of West Attica, Ag. Spyridonos Str., Egaleo, GR12243, Athens, Greece
\and
Laboratoire d'astrophysique de Bordeaux, Univ. Bordeaux, CNRS, B18N, all{\'e}e Geoffroy Saint-Hilaire, 33615 Pessac, France
\and
Dpto. de Matem\'{a}tica Aplicada y Ciencias de la Computaci\'{o}n, Univ. de Cantabria, ETS Ingenieros de Caminos, Canales y Puertos, Avda. de los Castros s/n, 39005 Santander, Spain
\and
LIRA, Observatoire de Paris, Universit\'{e} PSL, Sorbonne Universit\'{e}, Universit\'{e} Paris Cit\'{e}, CY Cergy Paris Universit\'{e}, CNRS, 5 Place Jules Janssen, 92190 Meudon, France
\and
Centre d’Etudes et de Recherche de Grasse (CERGA), ACRI-ST, Avenue Nicolas Copernic, Grasse, 06130, Provence-Alpes-C\^{o}te-d’Azur, France
\and
Center for Computational Astrophysics, Flatiron Institute, 162 Fifth Ave, New York, NY 10010, USA
\and
Monash University, 10 College Walk, Monash University, Clayton, VIC 3800, Australia
\and
University of Hertfordshire
\and
Universit\'{e} Rennes, CNRS, IPR (Institut de Physique de Rennes) - UMR 6251, 35000 Rennes, France
\and
Aurora Technology for European Space Agency (ESA), European Space Astronomy Centre (ESAC), Camino bajo del Castillo, s/n, 28692 Villanueva de la Ca\~{n}ada, 28692 Madrid, Spain
\and
Institut de Recherche en Astrophysique et Plan\'{e}tologie (IRAP), CNRS, CNES, Universit\'{e} de Toulouse, France
\and
Konkoly Observatory, HUN-REN Research Centre for Astronomy and Earth Sciences, MTA Centre of Excellence, H-1121, Konkoly Thege Mikl\'os \'ut 15-17, Budapest, Hungary
\and
ELTE E\"{o}tv\"{o}s Lor\'and University, Gothard Astrophysical Observatory, 9700, Szombathely, Szent Imre H. st. 112, Hungary
\and
Departamento de F\'{i}sica, Universidad T\'{e}cnica Federico Santa Mar\'{i}a, Vicu\~{n}a Mackenna 3939, San Joaqu\'{i}n, Santiago de Chile, Chile
\and
INAF - Osservatorio Astronomico di Trieste, via G.B. Tiepolo 11, 34143, Trieste, Italy
\and
Escuela Superior de Ingenier\'{i}a y Tecnolog\'{i}a - Universidad Internacional de la Rioja, Spain
\and
INAF - Osservatorio Astronomico di Capodimonte, Via Moiariello 16, 80131, Napoli, Italy
\and
Applied Physics Department, Universidade de Vigo, 36310 Vigo, Spain
\and
Centro de Investigaci\~{o}n Mari\~{n}a, Universidade de Vigo, CIM/GEOMA, 36310 Vigo, Galicia, Spain
\and
Aurora Technology for European Space Agency (ESA), European Space Astronomy Centre (ESAC), Camino bajo del Castillo, s/n, 28692 Villanueva de la Ca\~{n}ada, 28692 Madrid, Spain 
\and
Sorbonne Universit\'{e}, CNRS, UMR7095, Institut d'Astrophysique de Paris, 98bis bd. Arago, 75014 Paris, France
}

\date{Received ; accepted }

\abstract
{\gaia\ Data Release 4 (GDR4) is based on the processing and analysis of 66 months of data. 
It provides a wealth of data products to the community that supports research across 
a vast range of astrophysical fields, from Solar System studies and exoplanet research, to stellar astrophysics and stellar population characterisation, Milky Way studies, and extragalactic astrophysics.
}
{In this work we describe the astrophysical parameter characterisation made available through the {\it Gaia} archive.}
{We review the Astrophysical ParameterS Inference System (\apsis). We present the main new products from \apsis\ in GDR4 compared to {\it Gaia} Data Release 3. We then describe the contents of the 23 tables containing results from \apsis\ along with some guidance on best use.}
{The astrophysical parameter tables provide two billion source classifications, which include probabilities and classifications of galaxies and quasars; several million redshifts of galaxies and quasars; up to one billion stellar atmospheric and evolution properties; several hundred million emission-line and activity indicators; and chemical abundances of several million stars. Characterisation of the interstellar medium is also provided through individual star-by-star extinction estimates in several passbands, a 2D total galactic extinction map, and a 3D diffuse interstellar band map. In addition several supporting tools and data are also made available to the user. We demonstrate some examples of scientific exploitation of the dataset related to stars, young stellar associations, stellar clusters in the Milky Way arms, and the diffuse interstellar band in the local environment.}  
{}

\maketitle
\nolinenumbers

\section{Introduction}
\label{sec:introduction}

Thanks to the \gaia\ mission, one of the biggest challenges that has been overcome in the past decade is obtaining precise knowledge of the positions and motions of stars across the Galaxy \citep{DR1-DPACP-18}.  Along with this kinematic information, we rely heavily on the knowledge of the physical and chemical properties of the source in order to best exploit the astrometric information and learn about the formation and history of stars and stellar populations in our Galaxy. Large efforts have been made in preparing ground-based and space-based photometric and spectroscopic surveys (e.g. \citealt{2000AJ....120.3340N,Geurts2006,2014SPIE.9147E..0NC,apogee17}), resulting in catalogues of stellar properties for large samples of stars covering different regions of the sky (e.g. \citealt{2013AJ....146..134K,2020A&A...638A..76Q,Andrae2023B,2025A&A...698A..91V,2025ApJS..276...69P}).     
The \gaia\ collaboration has always recognised the importance of source characterisation and is committed to providing this information to the community.

The Astrophysical ParameterS Inference System (Apsis; \citealt{Apsis2013,DR2-DPACP-43,DR3-DPACP-157,DR3-DPACP-158,DR3-DPACP-160}) is the processing chain 
within the \gaia\ Data Processing and Analysis Consortium (DPAC), and it was 
designed to produce classification and parametrisations of all sources observed
by \gaia\ based on the mean astrometric, photometric, spectrophotometric and spectroscopic products produced by \gaia\ DPAC.  
Object characterisation is a fundamental product made available to the scientific community.  It is led by the Coordination Unit (CU) 8 entitled `Astrophysical Parameters'.
By object characterisation, we imply (1) derivation of stellar parameters such as effective temperature (\teff), surface gravity (\logg), mass, age, spectral type, emission, and chemical abundances; (2) characterisation of the interstellar medium, such as individual estimation of extinction per star and a total galactic extinction map; and (3) extragalactic characterisation and classification, such as class probabilities of quasars (or QSOs) and galaxies as well as estimation of their redshifts.

Astrophysical parameters (APs) first appeared in \gaia\ Data Release 2 \citep{DR2-DPACP-36} in April 2018 with the estimation of \teff, extinction, radius, and luminosities using parallaxes and integrated photometry, based on 22 months of \gaia\ data \citep{DR2-DPACP-43}. Then, \gaia\ Data Release 3 (GDR3; \citealt{DR3-DPACP-185}) presented the first full publication of products from all fourteen scientific modules within the Apsis chain \citep{DR3-DPACP-157,DR3-DPACP-160,DR3-DPACP-158}.  The catalogue comprised the publication of over 600 products related to APs in a total of six dedicated tables, participation in three other \gdr{3}  tables (extragalactic; see also \citealt{DR3-DPACP-101},  and \gaiasource), and the publication of several multi-dimensional tables.
These products were based on the analysis of 34 months of \gaia\ data.
In \gaia\ Data Release 4 (GDR4; \citealt{DR4-DPACP-297}) this catalogue has been extended to increase not only the number of products but also the number of sources analysed by each module, thanks to the increased signal-to-noise ratio from a nearly doubling of the time baseline to 66 months of \gaia\ data.  In addition, the different modules within Apsis have benefited from continued scientific development of the algorithms, and 
systematic errors of internal data products have substantially improved.

In this paper we describe the catalogues of APs produced by CU8 in \gdr{4}.   
We begin with an overview of the modules within Apsis along with a summary of the input data and models (Sect.~\ref{sec:apsis}). We highlight the main changes compared to \gdr{3}  in Sect.~\ref{sec:new}, which include a new catalogue table structuring.  We then describe the contents of the CU8 tables in Sect.~\ref{sec:products}.  In Sect.~\ref{sec:uses} we provide some guidance on the uses and limitations of the catalogue, and we show some applications in Sect.~\ref{sec:app}.  In this paper we focus primarily on describing the content of the APs in \gdr{4}. 
The scientific validation of the CU8 products are described in the accompanying paper \cite{DR4-DPACP-245}.  
The \href{https://www.cosmos.esa.int/web/gaia-users/archive/}{GDR4 online documentation} \citep{2026gdr4.reptE....V} Chapter 16 \citep{2026gdr4.reptE..16U} also provides complementary material on individual modules and their quality assessment.  
Chapter 23 \citep{2026gdr4.reptE..23D} describes the \gaia\ archive and Chapter 25 \citep{2026gdr4.reptE..25H} gives the full data model description of the GDR4 products.

\section{Apsis modules, input data, and models}\label{sec:apsis}

\subsection{Overview of \apsis}

\begin{table}[]
    \centering
        \caption{Links to relevant parts of the online documentation for \apsis\ module description and use.}
            \label{tab:onlinedocuses}
    \begin{tabular}{lll}
    \hline\hline
    Apsis module & \multicolumn{2}{l}{Section of online documentation} \\
    & Module description & Uses and limitations\\
    \hline 
    \smsgen & \linktosect{sec_cu8par_apsis/ssec_cu8par_apsis_smsgen.html}{16.3.1} \\
      \dsc   &  \linktosect{sec_cu8par_apsis/ssec_cu8par_apsis_dsc.html}{16.3.2} & \linktosect{sec_cu8par_apsis/ssec_cu8par_apsis_dsc.html\#sssec:cu8par_apsis_dsc_use}{16.3.2.9} \\
       \gspphot  & \linktosect{sec_cu8par_apsis/ssec_cu8par_apsis_gspphot.html}{16.3.3} & \linktosect{sec_cu8par_apsis/ssec_cu8par_apsis_gspphot.html\#ssec:cu8par_apsis_gspphot_use}{16.3.3.7}\\
       \gspspec  &  \linktosect{sec_cu8par_apsis/ssec_cu8par_apsis_gspspec.html}{16.3.4} & \linktosect{sec_cu8par_apsis/ssec_cu8par_apsis_gspspec.html\#ssec:cu8par_apsis_gspspec_use}{16.3.4.7}\\
       \flame   & \linktosect{sec_cu8par_apsis/ssec_cu8par_apsis_flame.html}{16.3.5} & \linktosect{sec_cu8par_apsis/ssec_cu8par_apsis_flame.html\#ssec:cu8par_apsis_flame_use}{16.3.5.7}\\
       \espels  & \linktosect{sec_cu8par_apsis/ssec_cu8par_apsis_espels.html}{16.3.6} & \linktosect{sec_cu8par_apsis/ssec_cu8par_apsis_espels.html\#ssec:cu8par_apsis_espels_use}{16.3.6.7}\\
       \esphs  & 
       \linktosect{sec_cu8par_apsis/ssec_cu8par_apsis_esphs.html}{16.3.7} & 
       \linktosect{sec_cu8par_apsis/ssec_cu8par_apsis_esphs.html\#ssec:cu8par_apsis_esphs_use}{16.3.7.7}\\
       \espcs  & 
       \linktosect{sec_cu8par_apsis/ssec_cu8par_apsis_espcs.html}{16.3.8} &
       \linktosect{sec_cu8par_apsis/ssec_cu8par_apsis_espcs.html\#ssec:cu8par_apsis_espcs_use}{16.3.8.7}\\
       \espucd  & 
       \linktosect{sec_cu8par_apsis/ssec_cu8par_apsis_espucd.html}{16.3.9} &
       \linktosect{sec_cu8par_apsis/ssec_cu8par_apsis_espucd.html\#sssec:cu8par_apsis_espucd_use}{16.3.9.7}\\
       \ugc  & 
       \linktosect{sec_cu8par_apsis/ssec_cu8par_apsis_ugc.html}{16.3.10}
       & \linktosect{sec_cu8par_apsis/ssec_cu8par_apsis_ugc.html\#sssec:cu8par_apsis_ugc_use}{16.3.10.7}\\
       \qsoc  & 
       \linktosect{sec_cu8par_apsis/ssec_cu8par_apsis_qsoc.html}{16.3.11}
       & \linktosect{sec_cu8par_apsis/ssec_cu8par_apsis_qsoc.html\#ssec:cu8par_apsis_qsoc_use}{16.3.11.7}\\
       \tge   & 
       \linktosect{sec_cu8par_apsis/ssec_cu8par_apsis_tge.html}{16.3.12} &
       \linktosect{sec_cu8par_apsis/ssec_cu8par_apsis_tge.html\#ssec:cu8par_apsis_tge_use}{16.3.12.6}\\
       \uca  & 
       \linktosect{sec_cu8par_apsis/ssec_cu8par_apsis_uca.html}{16.3.13} & 
       \linktosect{sec_cu8par_apsis/ssec_cu8par_apsis_uca.html\#ssec:cu8par_apsis_uca_use}{16.3.13.7}{}\\
       \oa  & \linktosect{sec_cu8par_apsis/ssec_cu8par_apsis_oa.html}{16.3.14} & 
       \linktosect{sec_cu8par_apsis/ssec_cu8par_apsis_oa.html\#ssec:cu8par_apsis_oa_use}{16.3.14.7}\\
       \dibspec  & \linktosect{sec_cu8par_apsis/ssec_cu8par_apsis_dibspec.html}{16.3.15} & 
       \linktosect{sec_cu8par_apsis/ssec_cu8par_apsis_dibspec.html\#ssec:cu8par_apsis_dibspec_use}{16.3.15.6}\\
 
       \hline\hline
       
    \end{tabular}
    \tablefoot{The active links are to \linktosect{sec_cu8par_apsis/}{Chapter 16 Astrophysical Parameters, Sect. 3 of the online documentation}, and they lead to descriptions of individual modules and uses and limitations. }
\end{table}

\begin{figure}
    \centering
    \includegraphics[width=0.99\linewidth]{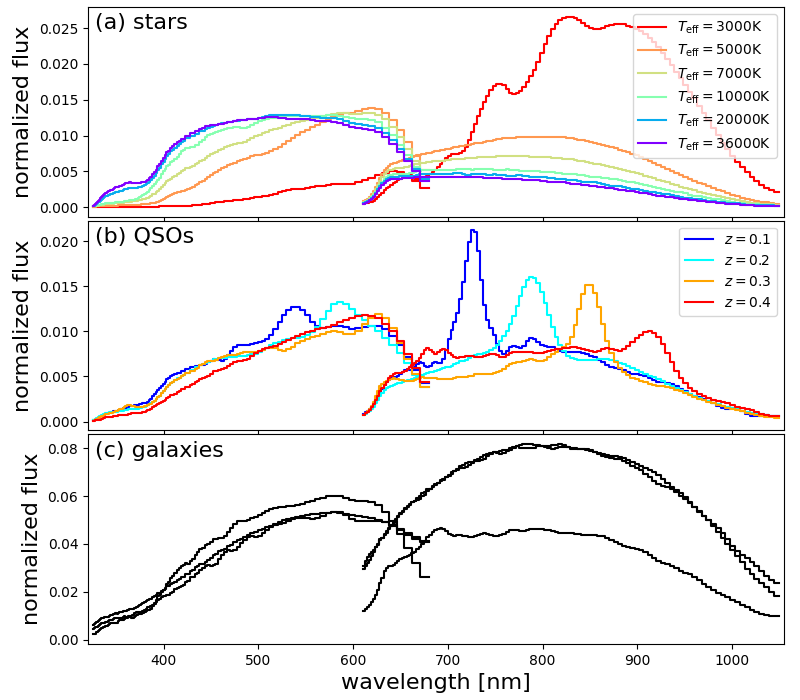}
    \caption{Illustrative examples of XP spectra sampled on the internal system used for \apsis\ processing with BP at short wavelengths and RP at long wavelengths. All XP spectra have been normalised by the integrated $G$-band flux. \textit{Panel a}: Stellar XP spectra of main-sequence dwarfs with negligible extinction at various effective temperatures. Note how the flux distribution shifts to shorter wavelengths as the temperature increases. \textit{Panel b}: 
    XP spectra of quasars (labelled QSO in figure).  They
    typically exhibit prominent emission features, and in these cases the \halpha\ is shifted by cosmological redshift $z$. \textit{Panel c}: XP spectra of galaxies.
    As \gaia\ detects point-like sources and galaxies are extended, their XP spectra are typically smeared to a more rounded shape.
    }
    \label{fig:xpspectra}
\end{figure}

\begin{figure}
    \centering
    \includegraphics[width=0.99\linewidth]{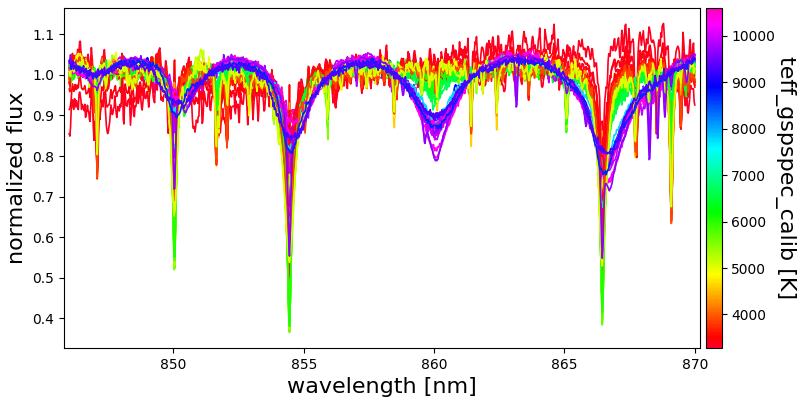}
    \caption{Illustrative examples of RVS spectra for stars with \logg\  $\sim 4.2$ and solar metallicity colour-coded by effective temperature. Cool stars exhibit numerous pronounced absorption features. Note that M stars ($\teff < 4000$ K) in particular can exhibit problems with the flux normalisation. Hot stars exhibit fewer absorption features and much broader lines.}
    \label{fig:rvsspectra}
\end{figure}

\begin{figure}
    \centering
    \includegraphics[width=0.95\linewidth]{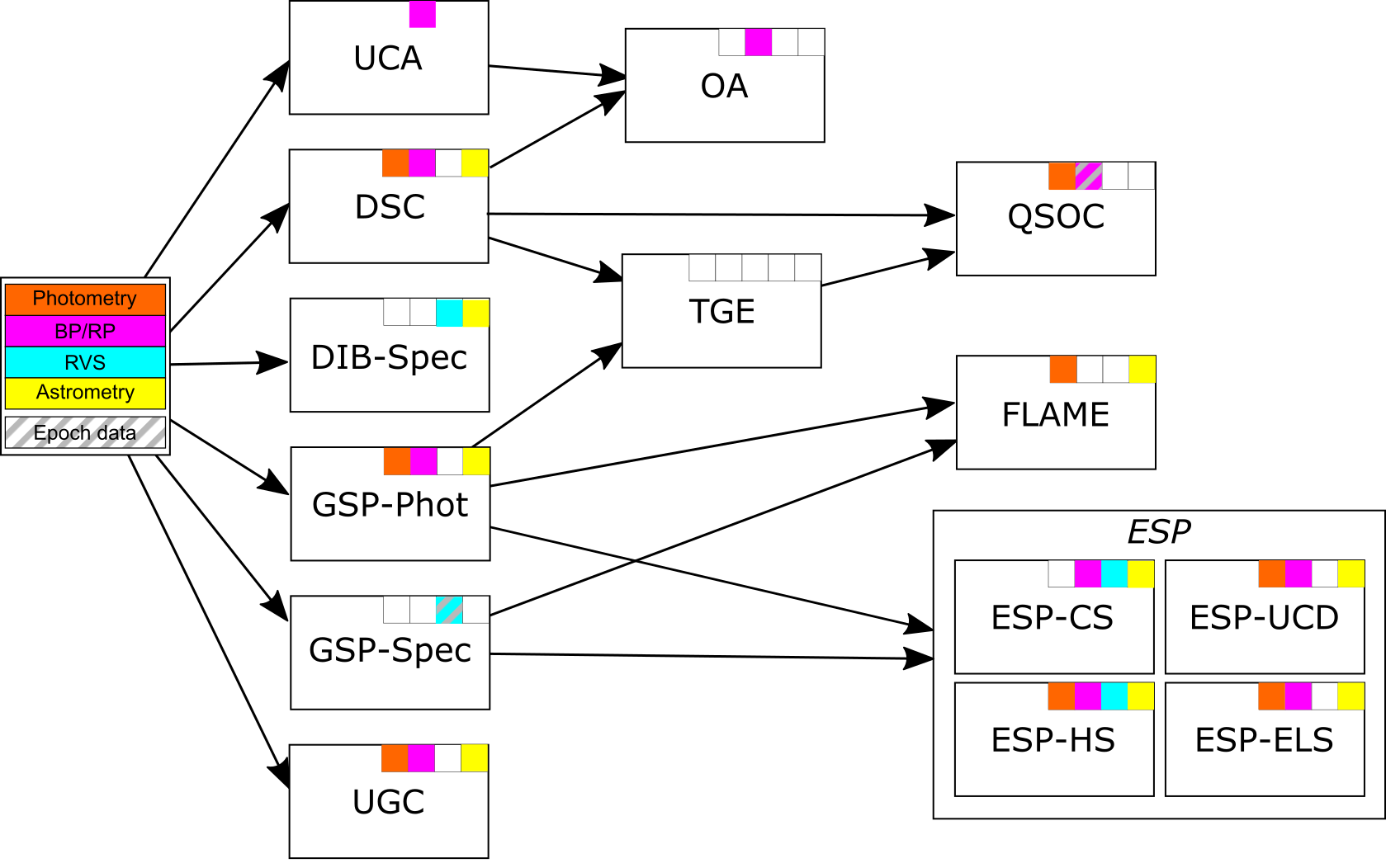}
    \caption{Workflow, input data, and dependences of the modules within the Apsis chain. }
    \label{fig:apsisworkflow}
\end{figure}

The \apsis\ chain is comprised of 14 individual modules, each responsible for producing different data products in the \gdr{4}.  
Each module processes a specific set of input \gaia\ data and uses different methodologies. 
They are responsible for providing (1) stellar spectroscopic
and evolution parameters across different regimes of the HR diagram -- including emission line and chromospheric activity indices, and chemical abundances, (2) characterisation of interstellar extinction on a star-by-star basis and as a 2D total galactic extinction map and 3D diffuse interstellar band (DIB) map, and (3) class probabilities and classifications of spectral types, emission line stars, and object types.  
The list of tables containing results produced by \apsis\ is provided in Table~\ref{tab:cu8tables}, while a summary of the available parameters is provided in Table~\ref{tab:cu8par_intro_what-parameters-general}.
The input data, models, and description of the methods in \apsis\ were explained in detail in \citet{DR3-DPACP-157},   
and each module is described in more detail in a dedicated section in the online documentation under \linktosect{sec_cu8par_apsis/}{Chapter 16, Sect. 3}. Table~\ref{tab:onlinedocuses} provides direct links to the online documentation sections.
In this section, and in the interest of new users of the APs, we provide a brief overview of the \apsis\ modules. For simplicity, for  the rest of the paper we classify these modules broadly into extragalactic, stellar, and interstellar categories, although some modules may provide results on more than one of these categories.  
The \apsis\ chain is initialised by a module known as \smsgen\ (see \href{\linktodoc/sec_cu8par_apsis/ssec_cu8par_apsis_smsgen.html}{the online documentation for details}), which produces sampled mean BP/RP spectra used in downstream processing.  It additionally calculates the used-in-processing parallax bias for \apsis modules.

\begin{table*}[]
    \caption{Input data, models, training data, data products, and dependences of the \apsis\ algorithms. }
    \label{tab:apsisalgorithms}
    \centering
       \scalebox{0.90}{
       
    \begin{tabular}{lllllllrrrrc}
    \hline\hline
    
module & category & object & \multicolumn{2}{c}{input data} & \multicolumn{2}{c}{inference model} & number & $G$\\ 
 && type &non-Apsis & Apsis  &models & empirical& (millions) & (approx.)\\
\hline
\dsc & probabilities, & SE &  XP, $\varpi$,&   &       & MLP/ &  1\,800 &$<21$\\
& classification & & pm, $G$  & & & Combined Classifiers&\\
\uca & classification & SE & XP & & & SOM & 1\,258 & $<21$ \\
\oa & classification & O & XP & (\dsc,\uca) & &SOM  & 139 & $<21$\\
\ugc & galaxy redshift & E & XP &  & &SVM & 6.4 & $<21.5$\\
\qsoc & quasar redshift & E & XP & (\dsc) & &  & 6 & $<21$\\
\gspphot & spectroscopic, & SI & XP, $\varpi,G$ & & MARCS/OB/ & & 999&$<20$\\
& interstellar, evolution & & \bpmag,\rpmag& & A/PARSEC \\

\gspspec & spectroscopic, & S & RVS & & MARCS/A & & 36&$<15.3$\\
 & abundances& & & & & &3.3 & $<15.3$\\

\espels & probabilities, & S & XP & \gspphot & & Random & 0.01& $<18.3$ \\
& classification, & & & & & Forest\\
& \halpha\ pEW & & & & &&343& \\
& spectral type & & & & &&334& \\
\esphs & spectroscopic & S & XP, RVS & \espels & A/OB & & 13 & $<18.3$\\
\espcs & spectroscopic & S & RVS & (\gspspec) & MARCS & & 2 & $<18.3$\\
 & & S & XP & (\gspphot) & MARCS & & 32 & \\
\espucd & spectroscopic & S & RP,$\varpi,G$ & & & Gauss.Proc. & 0.1 & $ < 21 $ \\
& \halpha\ pEW & & & & &&0.1& $<21$ \\
\flame &  evolution &S & $\varpi, G$ & \gspphot & MARCS/A/\basti & & 527&$<19$\\
 &  && & \gspspec & MARCS/A/\basti & & 30&$<15$\\
\tge & map & I & & \gspphot\ & & & -- & $<19$\\
\dibspec & interstellar & I & RVS & & & {Spectral comparison} & -- & {<16}\\
\hline
    \end{tabular}
    }
    
    \tablefoot{
     The following notation is used: XP = BP/RP spectra (through sampled mean spectra); RVS = RVS spectra;  
    $\varpi$ = parallax; pm = proper motions; and $G$ = \gaia\ photometry, which implies \gmag, \bpmag, and/or \rpmag.  
    Object type classification is S, E, I, and O for star,  extragalactic, interstellar, and outlier, respectively.  Under Apsis Input Data, values inside parentheses indicate that APs are used to initialise the analysis or as selection criteria only. 
    The MLP, SOM, and SVM stand for multi-layer neural networks, self-organised maps, and support vector machine, respectively.     
    
}
\end{table*}

\subsubsection{Extragalactic modules}
The Discrete Source Classifier, \dsc, provides class probabilities of an object being a star, quasar, and galaxy, based on several combinations of data for {1.8 billion sources}.  
In addition to the individual classifier probabilities, it provides object classifications based on a combination of the probabilities, that are designed to improve the completeness and purity of
the extragalactic sample.
DSC is described in detail in \cite{DR4-DPACP-273} and \cite{LL:SJA-003} provides further technical details.

The Unsupervised Classification Analysis, \uca, provides an object type classification based on self-organising maps~(SOMs) trained on XP spectra. These models consist of separate SOMs representing stars, galaxies and quasars, while the classification assigns the XP spectrum of each source to the best-matching neuron and corresponding class label for 1.26 billion sources.

The Outlier Analysis, \oa, processes the outliers from \dsc\ and \uca\ using a single dedicated SOM based on XP spectra.
139 million sources are grouped into SOM neurons according to the similarity of their XP spectra. For each neuron, \oa\ provides representative spectra and statistical characterisation of the objects associated with it.

The Unresolved Galaxy Classifier, \ugc,  identifies candidate unresolved galaxies from their XP spectra and publishes redshift estimates for approximately 6.4 million sources that satisfy the relevant quality criteria.

The Quasar Classifier, \qsoc, processes XP spectra of candidate quasars to produce redshifts for {4.7 million sources}.  Both \ugc\ and \qsoc\ additionally process 6.1 million gravitational lens candidate sources \citep{DR4-DPACP-206}.

\subsubsection{Stellar-based modules}
General Stellar Parametrizer -- Photometry, \gspphot, processes the mean XP spectra, photometry and astrometry to provide \teff, \logg, metallicity (\mh), iron-relative-to-hydrogen abundance ([Fe/H]), extinction ($A_0$), distance ($d$), and associated model parameters (radius, mass, age and extinction in several bands) for one billion stars ($G<20$) with \teff\ between 2\,500 and 50\,000 K.    
Here $A_0$ is the monochromatic extinction curve parameter defined at 542.9 nm. 
\gspphot\ processes each source using three stellar libraries 
-- MARCS \citep{2008AA...486..951G}, A \citep{2004A&A...428..993S}, OB \citep{2003ApJS..146..417L,2007ApJS..169...83L,2017arXiv170601859H}; see \citet{DR4-DPACP-192} for details -- and provides in addition to the three results, a best library result.   The \gspphot\ methodology and performance in \gdr{3}  was published in \cite{DR3-DPACP-156}.

The General Stellar Parametrizer -- Spectroscopy, \gspspec, processes the mean Radial Velocity Spectrometer (RVS) spectra to provide \teff, \logg, \mh, and alpha-relative-to-iron abundance ([$\alpha$/Fe]) for 36 million objects with typically $G<15.25$.  Calibrated parameters are also provided in the catalogue, and chemical abundances for 3.3 million stars are estimated.  
The \gspspec\ methodology and \gdr{3} content is described in \cite{DR3-DPACP-186}, and details of  \gdr{4} parameters, validation, and the calibration procedure is described in \cite{DR4-DPACP-265,LL:PAP-002}.  Results from two methods are available: the Matisse-Gauguin algorithm  and the ANN algorithm \citep{2006MNRAS.370..141R, Manteiga2010,2016A&A...585A..93R}, with the latter providing only the main spectroscopic parameters.

The Final Luminosity Age Mass Estimator, \flame, processes the spectroscopic parameters from \gspphot\ and \gspspec\ to produce  
luminosities, radii, 
radial velocity correction for gravitational redshift, masses, ages and evolutionary stage for 500 and 30 million sources, respectively.
The \flame\ algorithm description and validation is discussed in \cite{DR4-DPACP-238}. 

The Extended Stellar Parametrizer -- Cool stars, \espcs, processes RVS spectra to produce indices of stellar chromospheric activity, and XP spectra to produce emission parameters, focussing on the \teff\ range of {3000 - 7000} K.  \espcs\ was first described in \citet{DR3-DPACP-175} focussing on the RVS-based analysis in \gdr{3}.  
Lanzafame et al. (in prep.) describes the new methodology implemented in \gdr{4} for estimating mass accretion, while 
\citet{DR4-DPACP-278} describes the scientific validation of the \espcs\ results from \gdr{4}.

The Extended Stellar Parametrizer -- Ultra Cool Dwarfs, \espucd, processes RP spectra of ultra-cool dwarfs (UCD) with \teff\ ranging from  $1000 - 3000$ K and provides \teff\  and a youth indicator of pre-main-sequence status.   \espucd\ was first described in \citet{DR3-DPACP-157} and important updates for \gdr{4} are provided in the \href{\linktodoc/Data_analysis/chap_cu8par/sec_cu8par_apsis/}{online documentation, Sect. 16.3} \citep{2026gdr4.reptE..16U}.

The Extended Stellar Parametrizer -- Emission line stars, \espels, provides a spectral-type  for 
roughly 334 million sources, and subsequently analyses emission line stars using the BP and RP spectra. More details of the methodology and content of \gdr{4} are available in  \citet{DR4-DPACP-239}.

The Extended Stellar Parametrizer -- Hot stars, \esphs, uses the spectral tag of O, B, A from \espels\ to initiate the processing of the XP spectra in conjunction with the RVS spectra -- when available -- to provide \teff, \logg, \mh, \vsini, \ag, and $R_\mathrm{0}$ for stars with $7500 < \teff < 50\,000$ K.  Here, \ag\ is extinction in the $G$ band and \rzero\ is the total-to-selective interstellar extinction ratio.  
\esphs\ was first described in \citet{DR3-DPACP-157} and \citet{2024ees..conf...59F} provides further description and validation of the products in \gdr{3}. 

\subsubsection{Modules producing interstellar medium products}

The Total Galactic Extinction module, \tge, processes the best library \azero\ from \gspphot\ and uses selected stars outside the interstellar medium (ISM) layer ($|Z| > 300$ pc) as tracers of the total extinction to produce a 2D all-sky total Galactic extinction map at several HEALPix \citep{2005ApJ...622..759G} levels.
The Diffuse Interstellar Bands module, \dibspec, processes the RVS spectra, in bins of galactic longitude, latitude and distance, and produces mean RVS spectra representative of the DIBs in the local ISM.  \dibspec\ was first published in the \gaia\ Focussed Product Release (FPR) and is described in \citet{FPR-DPACP-196}.

\subsection{Input data to \apsis}

The products from CU8 are based on the mean upstream \gaia\ products: mean astrometric solution (parallaxes, proper motions, \citealt{DR4-DPACP-208}) including an updated parallax-bias correction function \citep{DR4-DPACP-207}, the mean photometry (\gmag, \bpmag, \rpmag, \citealt{DR4-DPACP-281}),  the mean low resolution BP and RP spectrophotometry \citep{DR4-DPACP-288,DR4-DPACP-282,DR4-DPACP-287}, and the mean high resolution RVS spectra \citep{DR4-DPACP-241}.  Some examples of typical BP/RP and RVS spectra are shown in Fig.~\ref{fig:xpspectra} and Fig.~\ref{fig:rvsspectra}.  The use of the BP/RP spectra relies heavily on the knowledge of an instrument model and dispersion law, while the RVS spectra are typical of high-resolution spectra. 
In addition, some of the CU8 modules exploit results from within \apsis.
This is illustrated in Fig.~\ref{fig:apsisworkflow} 
which labels each of the fourteen scientific modules of the \apsis\ chain,  and 
indicates by the coloured boxes the input data to the module.  For example, the module \espcs\ uses as input data the BP/RP and RVS spectra along with astrometry, while \flame\ uses the output of \gspphot\ and \gspspec, along with photometry and astrometry.
The arrows indicate the workflow and provide the technical and/or scientific dependences among the modules. 
Some infra-red photometry is also used in addition to the \gaia\ data to provide 
additional results from \dsc.

For the parallax bias, photometry, and passbands, \apsis\ -- like all other DPAC systems -- used non-final versions, referred to as \fieldName{passpands_used_in_processing} and \fieldName{parallax_bias_used_in_processing}.  
Revised versions are made available with the main release (both versions for the passbands).

\subsection{Input models and training}
Along with the input data, each module uses either a forward modelling approach, based on empirical or synthetic spectra, or a data-training approach to derive the catalogue products.   
The reader is referred to \cite{DR4-DPACP-192} which provides an extensive description of the  atmospheric models and \gaia\-simulated spectra used in the context of \apsis\ (not restricted to \gdr{4}). 
For the stellar-based modules, the determination of the atmospheric parameters is done typically in a forward-based model approach, where simulated synthetic spectra -- which account for the instrument model and dispersion law \citep[see][for details]{DR4-DPACP-282} 
-- are compared to the observed data.  
In addition to these, some of the stellar-based modules use evolution models (PARSEC \citealt{Bressan12} or  \basti, \citealt{2018ApJ...856..125H}).
In Table~\ref{tab:apsisalgorithms} we summarise the input data, the model dependences, and inference methods along with the approximate number of results in \gdr{4} and the approximate limiting magnitude  for each module.

\section{What is new compared to \gdr{3}}\label{sec:new}

There are several important changes to the content of the AP tables in \gdr{4} compared to \gdr{3}.  We summarise the differences here.  
\subsection{Table structuring}\label{sec:tablestructuring}
In \gdr{3} most of the source-based non-multi-dimensional products, which we refer to here as 1D APs, are found in the tables \aptable\ and 
\apsupptable.  In \gdr{4} this has changed.  All of the parameters that were previously in these tables, and some additional new parameters are now found in one of eight new tables named according to their content.  For example, the table \aphotfull\ is dedicated to products that focus uniquely on hot stars, while the table \aprvsfull\ provides all of the parameters derived using the RVS spectra only. 
For the rest of this article, we drop the prefix \fieldName{gaiadr4.} and refer only to the table names.  The full list of the tables containing CU8 products is given in Table~\ref{tab:cu8tables}, and the second column indicates if a table is new. An additional change is that \gdr{4} does not contain any of the tables relevant to the discontinued Multiple Source Classifier (\msc) from \gdr{3}.

\begin{table*}
\caption[\gdr{4} tables with astrophysical parameters]{\gdr{4} tables with
astrophysical parameters from CU8.}
\label{tab:cu8tables}
\centering
\scalebox{0.9}{
\begin{tabular}{lll}
\hline\hline
Table name & Status & Content description \\
\hline
\multicolumn{3}{l}{Source-based (1D) tables}\\
\apclass & new & class probabilities and classifications using \gaia\ data\\
\apclassir & new & class probabilities and classifications using additional IR data\\
\apxp & new & stellar parameters, distance, and extinction derived from XP spectra\\
\apxpsupp & new & as \fieldName{ap_xp} for individual stellar libraries\\
\aprvs & new & stellar parameters derived from RVS spectra\\
\aphot & new & stellar parameters for stars with \teff$>$7500~K from XP and RVS data\\
\apemission & new & parameters related to activity or emission of stars\\
\apchem & new & chemical abundances derived from RVS spectra\\
\hline
\multicolumn{3}{l}{Multi-dimensional source-based tables}\\

\apxpepoch & new & time-series of parameters of UCDs from RP spectra \\
\aprvsepoch & new & time-series of parameters of Cepheids and RR Lyrae stars from RVS spectra\\
\mcmcsamples & & MCMC samples from \gspphot \\
\hline

\multicolumn{3}{l}{Multi-dimensional group-based tables}\\
\oaneuron & & self-organising map (SOM) of outliers \\
\oaspectra & & prototype XP spectra for each SOM neuron \\
\ucaneuron & new & pre-trained SOMs of stars, galaxies, and quasars \\
\ucaspectra & new & prototype XP spectra for each SOM neuron\\
\tgetable & & 2D extinction map at HEALPix levels 6-11 \\
\tgeopttable & & 2D extinction map using optimal HEALPix up to level 9\\
\ismparams & fpr & parameters relating to DIBs \\
\ismspectra & fpr & stacked DIB spectra\\
\hline
\multicolumn{3}{l}{Source-based tables shared with other DPAC processing units}\\
\gaiasource & new & subset of stellar parameters and class probabilities \\
\galcandidates & &  galaxy parameters and class probabilities \\
\qsocandidates &  &  quasar parameters and class probabilities \\
\gravlens & new & {galaxy and quasar redshifts of candidate gravitational lenses} \\
\hline\hline
\end{tabular}
}
 \tablefoot{Status: The terms `new' and `fpr' respectively indicate that the table is new in \gdr{4} compared to \gdr{3} or the table first appeared in the \gaia\ FPR. Detailed table descriptions are available in the online documentation, which are linked directly to this table. 
 Additional tables containing training sources are not listed here; see Sect.~\ref{sec:tools}.  All table names are preceded by \fieldName{gaiadr4.}.}
 
\end{table*}

\subsection{Number of sources}
Thanks to the increased signal-to-noise ratio of the input data from the 66-month baseline in \gdr{4} compared to 34 months in \gdr{3}, and the optimisation
of the technical aspects of the \apsis\ chain, most products available in \gdr{4} will have an increased number of sources processed.
For example,  results on one billion stars from \gspphot\ are available in \gdr{4}, while results on 36 million stars from \gspspec\ are available (see Table~\ref{tab:apsisalgorithms}). 
These numbers were 480 million and 6 million, respectively, in \gdr{3}.

\subsection{Contents of \gaiasource}
The table \gaiasource\ in \gdr{3} contained a subset of stellar parameters from \dsc\ and \gspphot, with the aim to make the table querying easier for inexperienced users of ADQL language.  
In \gdr{4}, the concept of this table is to now provide the user a `consolidated' set of parameters (see \href{\linktodoc/Catalogue_consolidation/chap_cu9cva/}{the section on Consolidation in the online documentation} for details).  
As an example, the parallax that is provided may come from the non-single star analysis instead of the standard single-star processing, if it is deemed more appropriate for the source.
In the case of the astrometry, a complementary table \allsourceastrometry\ contains the solutions of the single-star processing for all sources in \gaia.

\begin{figure}
    \centering
    \includegraphics[width=\linewidth]{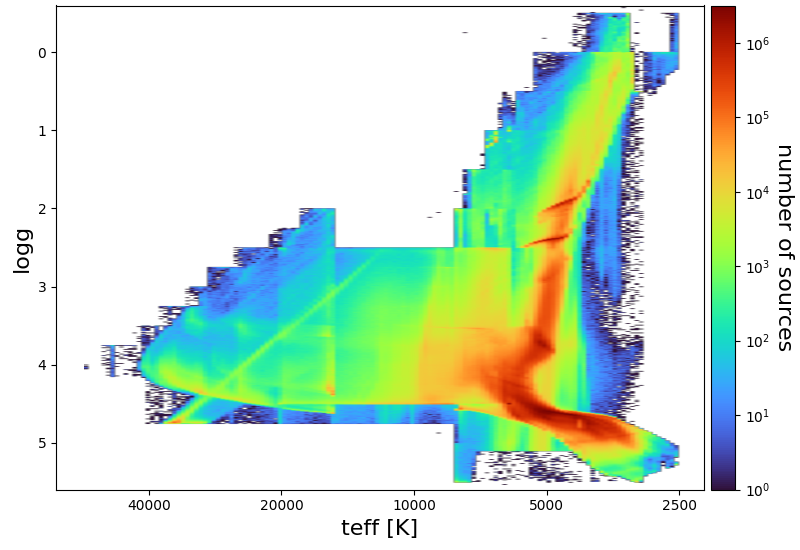}
    \caption{Kiel diagram for all sources taken from \texttt{gaia\_source} that have combined temperature and surface-gravity estimates.}
    \label{fig:kiel_gaiasource}
\end{figure}

For the APs in \gaiasource\ a similar effort has been made to attempt to make available the most appropriate stellar properties for the source under question.
Therefore the \teff\ and \logg\ that are available in this table may come from \gspphot, \gspspec, \espucd, \espcs, or \esphs.   
For the case of \mh\ if the star is an RR Lyrae variable classified by CU7 (Variability), then the CU7 metallicity is assigned instead of the CU8 one, and no \teff\ or \logg\ is available in this case.  
In addition to these parameters, a flag \linktogsparam{gaia_source}{ap_origin} indicates in which table the parameter is found, because it is not possible to know from the name of the field (\fieldName{teff}, \fieldName{logg}, \fieldName{mh}).
Note that in the case of a UCD, the table origin is \apxp\ but only the \teff\ is filled.
For extinction and reddening (\fieldName{ag} and \fieldName{ebpminrp}), the following are the origin of its estimate: \gspphot, \esphs, or CU7 if its an RR Lyrae, and this is specified in \fieldName{extinction_origin}.
The decision tree concerning these APs is shown in Fig.~\ref{fig:decisiontree} in 
App.~\ref{app-gaiasource} 
and further details are found \href{\linktodoc/Catalogue_consolidation/chap_cu9cva/sec_cu9cva_coin/}{in the online documentation}.
A Kiel diagram using \teff\ and \logg\  from \gaiasource\ is shown in \figref{fig:kiel_gaiasource}.
In addition to the stellar parameters, some class probabilities and distances are also available in \gaiasource\,, and these come from \dsc\ and \gspphot, respectively, just as in \gdr{3}.

\begin{figure}
    \centering
    \includegraphics[width=1\linewidth]{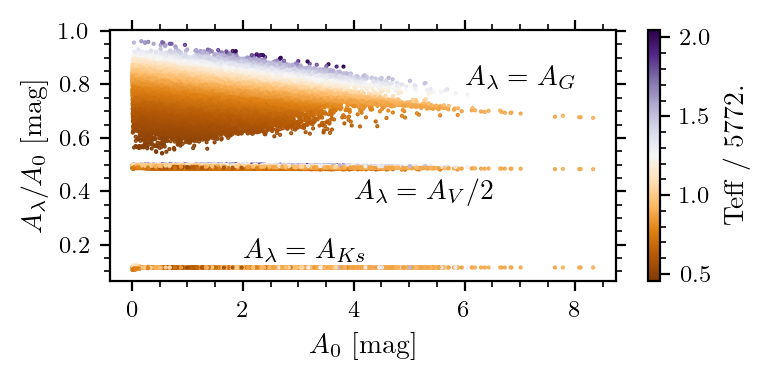}
    \caption{Extinction coefficients as a function of $A_0$ for several photometric bands colour-coded by \teff/T$_{\rm eff,\odot}$ for a random sample of {100\,000} solar-metallic dwarf stars. Results for $A_V$ have been divided by two for visualisation purposes.}
    \label{fig:gspphot_extinction}
\end{figure}

\begin{figure*}[ht]
    \centering
    \includegraphics[width=0.99\linewidth]{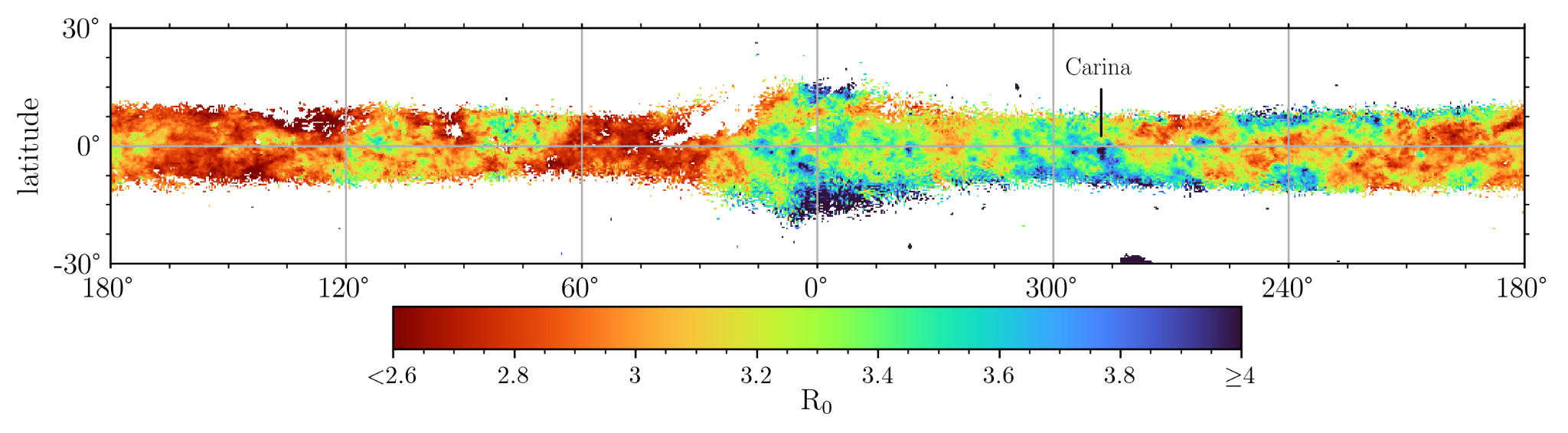}
    \caption{Distribution of the extinction parameter $R_0$ in the \aphot\ table as a function of galactic latitude and longitude.}
    \label{fig:rzero-galactic}
\end{figure*}

\begin{figure}
    \centering
    \includegraphics[width=0.95\linewidth]{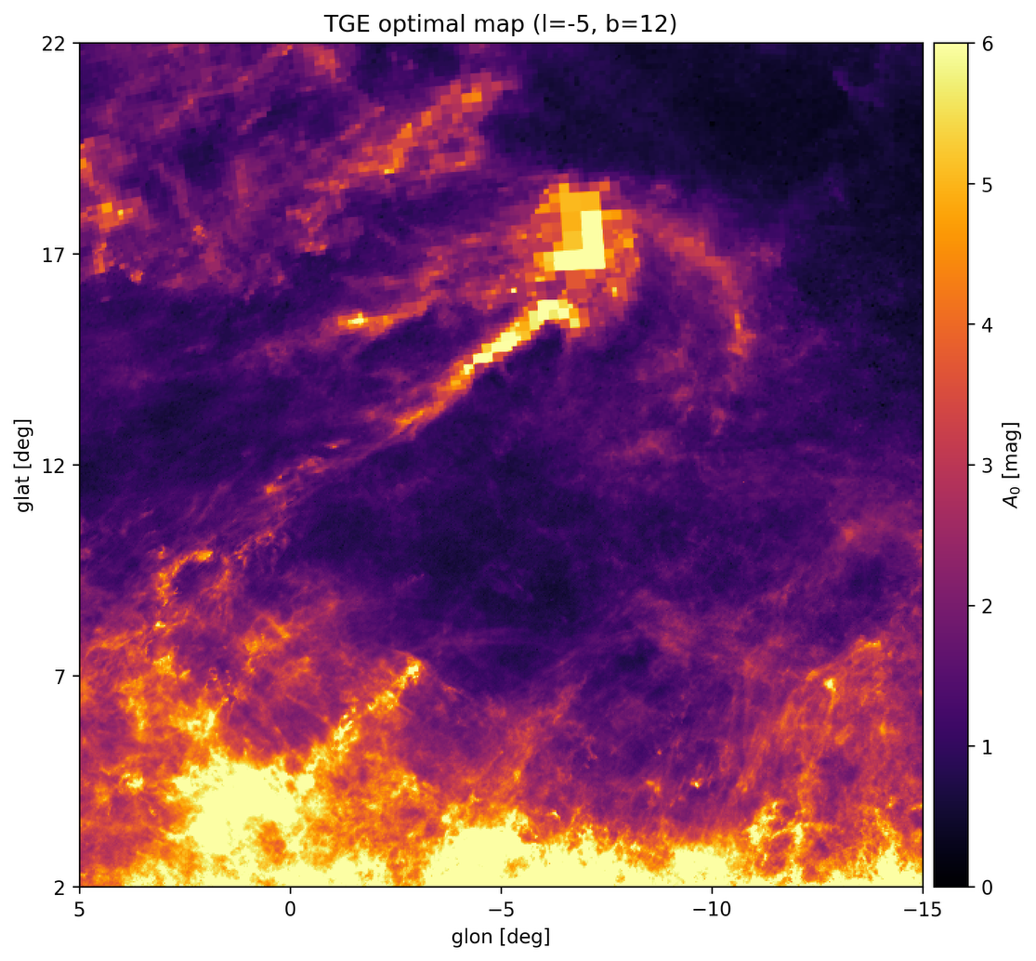}
    \caption{Map of total Galactic extinction provided by \tgetable\ when sampling to the smallest HEALPix available with at least four tracers. The area of the sky shown corresponds to the $\rho$ Oph region, centred on $l,b = (-5^\circ,12^\circ)$. }
    \label{fig:newtge}
\end{figure}

\begin{figure}
    \centering
   \includegraphics[width=0.85\linewidth]{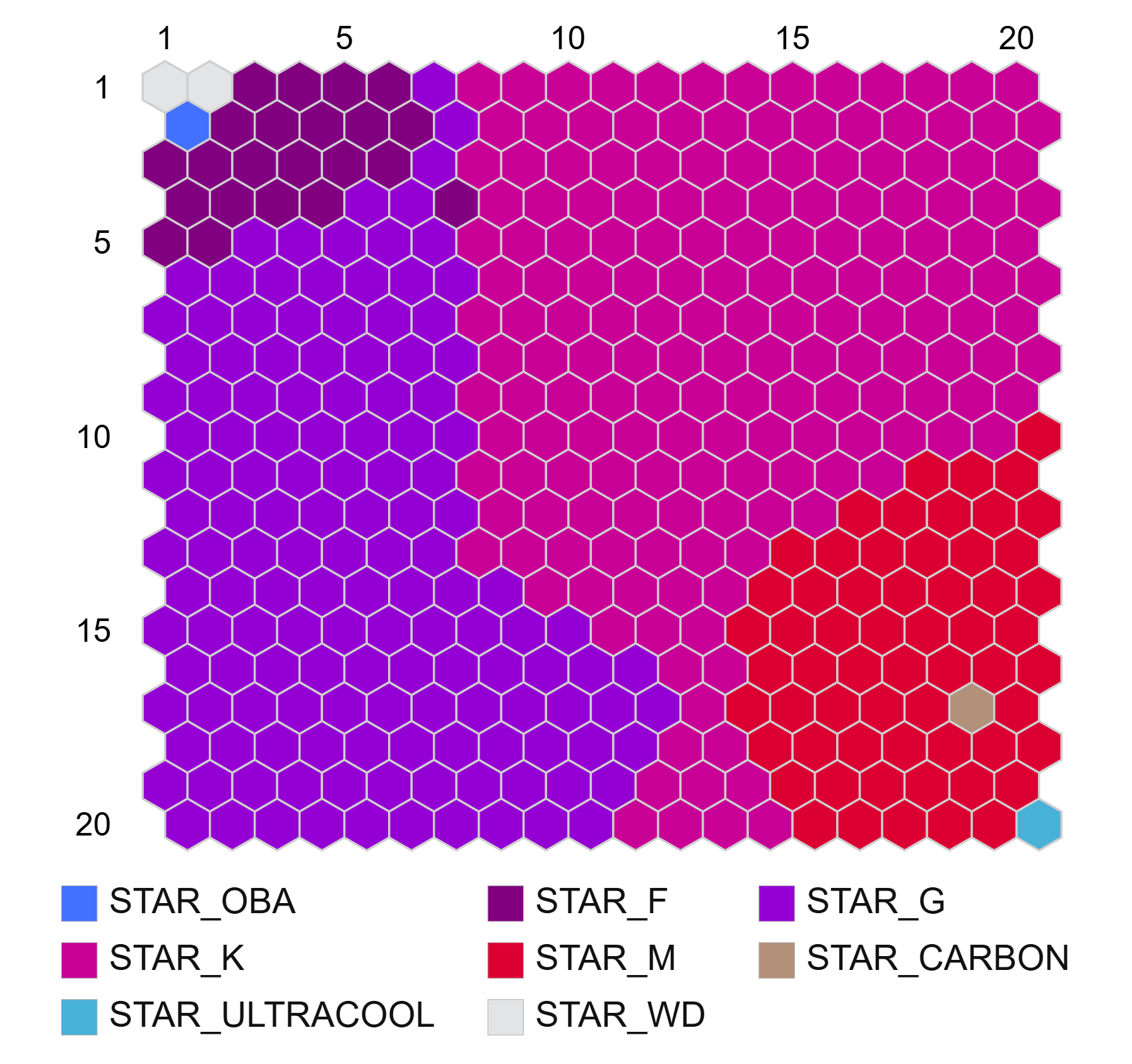}
    \caption{Stellar training map of \uca. Each neuron is labelled according to the most abundant class among the training sources assigned to it. For the stellar map, these labels mainly follow the MK spectral classification.}
    \label{fig:new-uca}
\end{figure}

\subsection{New products}

\gdr{4} is accompanied by many new products from CU8. Most of these are presented as new fields in the source-based 1D tables (\apclass, \apxp, etc.), and some products are a result of the processing of the epoch data (see Sect.~\ref{sec:epochspectra}). Here we describe the new 1D data products.

The \dsc\ module provided class probabilities of a source being a star, binary, white dwarf, galaxy, or quasar in \gdr{3} using three classifiers. In \gdr{4}, there are now six classifiers, each using different datasets and approaches, that provide probabilities that the source is a star, galaxy, or quasar. 
The \dsc models consist of three neural networks (\texttt{Allosmod}, \texttt{Specmod} and \texttt{SpecmodSupp}), and three combinations of their probabilities (\texttt{Combmod}, \texttt{Combmod-$\alpha$}, and \texttt{CombmodSupp}).  Different combinations provide more or less pure or complete samples \citep{DR4-DPACP-273}.

In addition to providing atmospheric parameters, $d$ and \ag, \azero, \abp, \arp, \gspphot\  provides several new parameters associated with the optimal model for each source: \mh, initial mass and age from the stellar isochrones, extinction in the following additional bands  $V, J, H, K_s, W_1, W_2$ (Johnson, 2MASS, and WISE) and $E(B-V)$, and absolute magnitudes in the same bands except for $V$.  The latter come directly from the stellar isochrones which did not include $M_V$.
In Fig.~\ref{fig:gspphot_extinction} we show the extinction in several bands for 100\,000 random dwarf stars with solar metallicity (\fieldName{logg_gspphot}~$>3.7$ and $-0.2<$~\fieldName{mh_gspphot}~$<0.2$), colour-coded by \teff, which illustrates the \teff- and \azero-dependence of \ag\ due to the large width of the $G$ band.
The y-axis displays the ratio of extinction in one band to $A_0$ as a function of $A_0$, for the $V, G$, and ${K_s}$ bands.

The \flame\ module, responsible for providing mass and evolution parameters, now also provides the associated model parameters of \logg, \teff, \mh, and \lum, along with the log posterior of the model fit.  These can be used as quality indicators of the model parameters.
In addition to these, the model-inference method has been updated, and a strong solar-metallicity prior that was imposed in \gdr{3} is no longer imposed, therefore providing masses and ages for all metallicities.

The \esphs\ module, which focuses on hot stars, now estimates \feh\ in addition to \teff\ and \logg.  In \gdr{4}, the total-to-selective extinction ratios, $R_0$ and $R_V$, are also estimated, called \fieldName{rzero} and \fieldName{rv} respectively (it adopts the extinction function of \citealt{2023ApJ...950...86G}). 
The distribution of $R_0$ with galactic coordinates is presented in Fig.~\ref{fig:rzero-galactic}.  $R_0$ typically ranges from values of 2.5-4.0 and higher $R_0$ is typically seen in directions towards the galactic centre, as expected, i.e. between --90$^\circ$ and +30$^\circ$ (+285--30$^\circ$) in galactic longitude.

Since \gdr{3}, the \espels\ module provides a measurement of the pseudo-equivalent width (EW) of \halpha. For \gdr{4}, it also provides the probability that \halpha\ is in emission.

The \espucd\ module now provides a youth index parameter, \fieldName{youthindex_espucd}, in addition to the \teff.  It is an indicator of potential youth derived from the RP spectra and can be used to help distinguish pre-main-sequence candidates from main-sequence dwarfs.  In addition to this new parameter, the \espucd\ module also provides results on epoch-based spectra (see \secref{sec:epochspectra}).

The \tge\ module now provides an extinction map reaching up to HEALPix level 11, thanks in part to the ability to process stars with \gspphot\ extinctions down to $G<20$, and in part to including extinction estimates of all stars brighter than $G = 15$  -- in \gdr{3} the highest resolution was HEALPix 9.    Additional statistics on \azero\ are also provided ({\fieldName{mean}}, {\fieldName{mode}}, {\fieldName{median}}, {\fieldName{absolute deviation}}).  Figure~\ref{fig:newtge} illustrates the variable resolution that the map provides, when using the smallest HEALPix with at least 4 extinction tracers. The smallest HEALPixels at level 11 have an area of 2.95 square arcminutes ($1.72' \times 1.72'$).

The \dibspec\ products first appeared in the \gaia\ FPR \citep{FPR-DPACP-196}, and they are now a part of the full \gaia\ release.  
Compared with the FPR, the \gdr{4} $W_{8621}$ map extends to significantly larger distances from the Sun and provides higher resolution in both angular position and distance (see Sect.~\ref{sec:app-dib}).

The \uca\ is a new module in the \apsis\ chain that provides an unsupervised classification of \gaia\ sources from XP spectra. It uses three pre-trained SOMs, built separately for stars, galaxies and quasars. These maps organise sources with similar spectral shapes into neighbouring neurons, providing a structured representation of the XP spectral diversity for each object type.
During classification, the XP spectrum of each source is compared with the trained maps. The source is then assigned to the best-matching neuron in the most suitable map, which provides the corresponding class label. Sources that cannot be reliably assigned to any of the maps are identified as outliers and passed to \oa.
An example of the SOM model used by \uca\ for the classification of stellar sources is illustrated in \figref{fig:new-uca}.  

In addition to providing redshifts of quasars, \qsoc\ now provides a second best estimate of redshift (\fieldName{redshiftalt}) along with {their associated log-posterior probabilities, probabilities to stand within their confidence intervals, and the absolute magnitudes of the quasar
normalised to 10 pc using a flat $\Lambda$-CDM cosmology with $H_0 = 67.66$ km s$^{-1}$ Mpc$^{-1}$ and $\Omega_{\Lambda} = 0.69034$ \citep{2020A&A...641A...6P}. As two quasars at different redshifts cover different rest-frame wavelengths, we also normalise the observed spectral range to correspond to $z=2$ quasars in the \textit{Gaia} G band (see  \linktosect{sec_cu8par_apsis/ssec_cu8par_apsis_qsoc.html}{the online documentation Sect. 16.3.11.4} for more details).

The \gspspec\ module derives chemical abundances of 21 species along with the spectroscopic parameters.  The implementation of the quality flag has evolved significantly, and abundances of the following  elements  are new in \gdr{4}: Na, Al, P, Cl, K, Sr, Sm, Hf.

\subsection{Processing of epoch spectra}\label{sec:epochspectra}
The scope of CU8 is to process the mean \gaia\ products to produce astrophysical parameters.  
In \gdr{4} two of the modules also processed the epoch spectra for a focussed set of stars in order to produce stellar parameters on an epoch-by-epoch basis. 
The first of these is \espucd\ responsible for the analysis of UCDs.   Epoch spectra are processed for 8796 sources to produce time series of \teff\ and EWs of variable sources, and these are available in the \apxpepoch\ table.  An example of the timeseries is shown in \figref{fig:apxp_epoch} and compared with the mean derived property from \espucd\ for \teff\ and from \espels\ for EW. 
The second of these is \gspspec.  The table \aprvsepoch\ contains the time series of stellar parameters for over 8000 Cepheids and RR Lyrae.  An example of one of the time series is shown in \figref{fig:aprvs_epoch}.
Some issues have been found with some fields in these two tables and they are described in Sect.~\ref{sec:knownissues} and on the  \href{https://www.cosmos.esa.int/web/gaia/dr4#knownissues}{gaia cosmos known issues pages}.

\begin{figure}
    \centering
    \includegraphics[width=\linewidth]{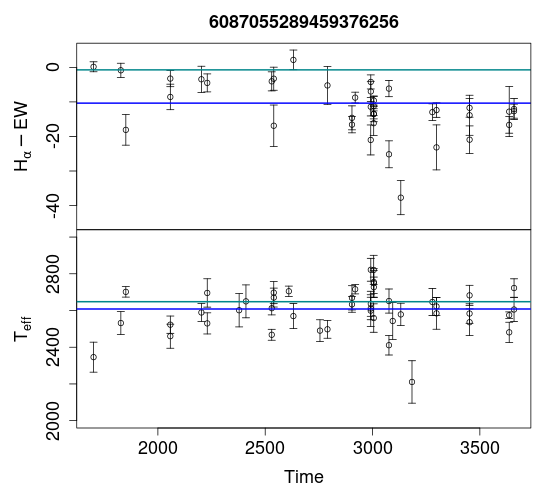}
    \caption{Time series of the \teff\ and H$_\alpha$ pseudo-EW measurements in epoch RP spectra for GDR4  6087055289459376256. The $x$-axis represents the barycentric light-travel-time-corrected timestamp for each observation - 2455197.5 (day). Turquoise lines mark the estimates from combined spectra (from \espels for the pseudo-EW and from \espucd for \teff), while blue lines show the weighted means based on the epoch values and associated uncertainties. }
    \label{fig:apxp_epoch}
\end{figure}

\begin{figure}
    \centering
    \includegraphics[width=0.9\linewidth]{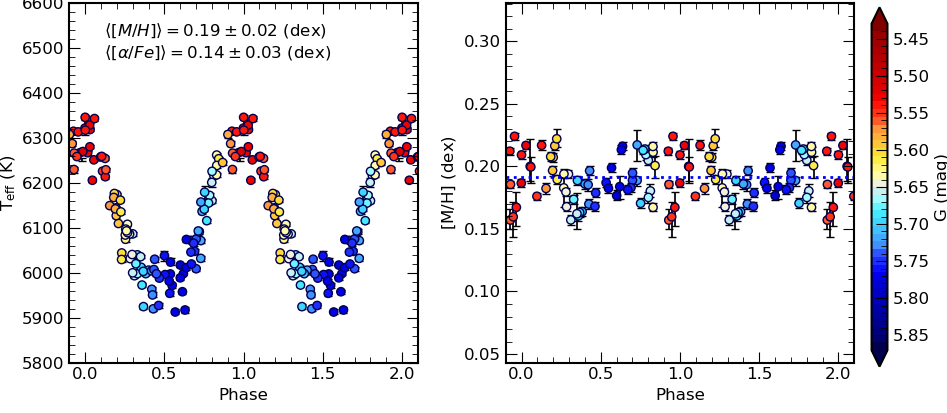}
    \caption{Individual estimations of \gspspec\ \teff\ and \feh\ for the Cepheid GDR4 4307796505080583552 folded by the main pulsating period of 4.7 days. Data points have been filtered on $\sigma(\teff) <125$ K, $\sigma(\logg) < 0.25$, and \fieldName{gspspec_logchisq}$ < -3 $.}
    \label{fig:aprvs_epoch}
\end{figure}

\section{Description of the products}\label{sec:products}

Table~\ref{tab:cu8tables} summarises the content of each of the 23 tables containing APs from CU8, and Fig.~\ref{fig:gmagcolor} illustrates, for the source-based tables, the observable space of \gmag\ and \bprp\ for which APs have been derived.  
In this section we describe these products on a table-by-table basis.

\begin{figure*}
    \centering
    \includegraphics[width=0.23\linewidth]{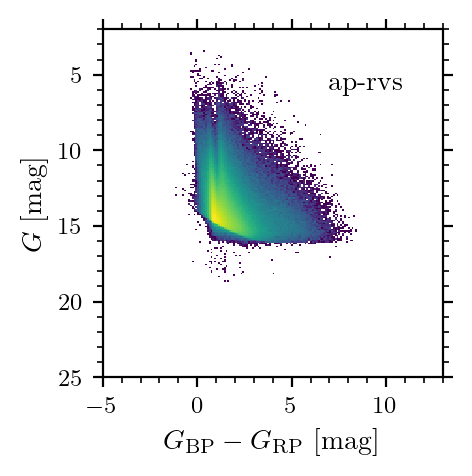}
    \includegraphics[width=0.23\linewidth]{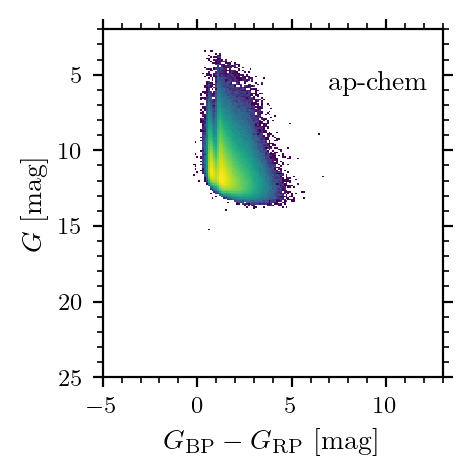}
    \includegraphics[width=0.23\linewidth]{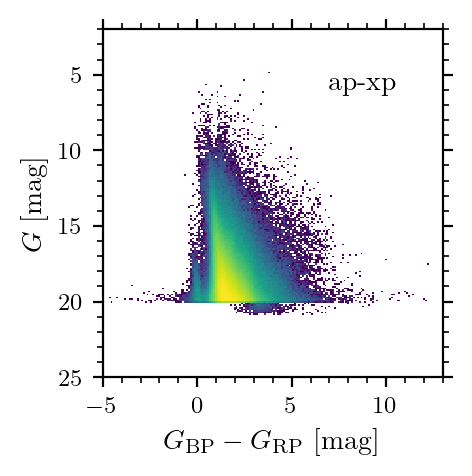}
    \includegraphics[width=0.23\linewidth]{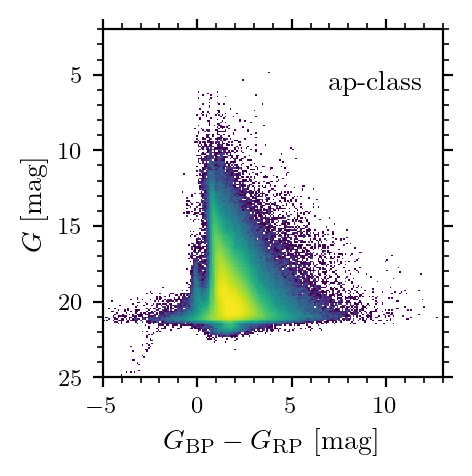}
    \includegraphics[width=0.23\linewidth]{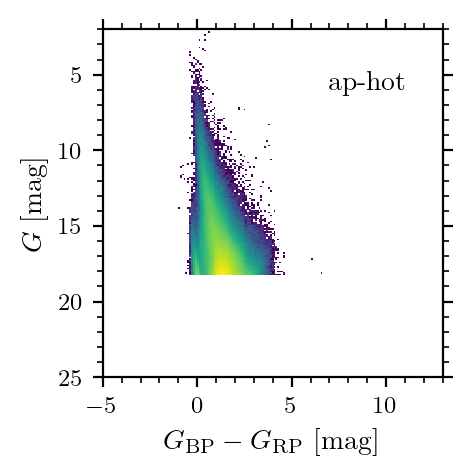}
    \includegraphics[width=0.23\linewidth]{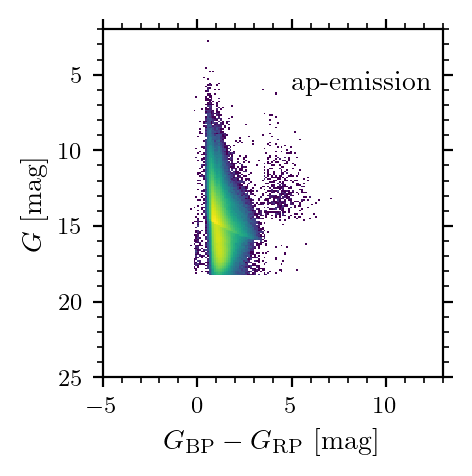}
    \includegraphics[width=0.23\linewidth]{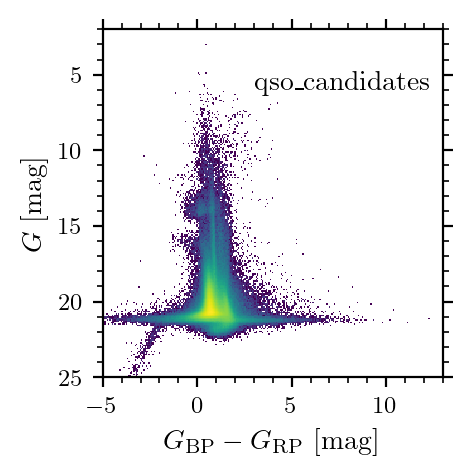}
    \includegraphics[width=0.23\linewidth]{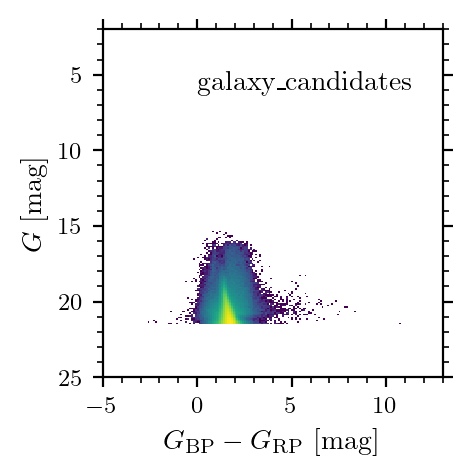}
    \caption{Density distribution of sources with results produced by \apsis\ in the colour--observed magnitude plane for source-based tables. All figures have been produced with a random sample of 1\,000\,000 sources.  Yellow indicates highest density. }
    \label{fig:gmagcolor}
\end{figure*}

\subsection{Field names}

The full list of parameter types available in \gdr{4} are described in Table~\ref{tab:cu8par_intro_what-parameters-general}.  
In the first column we give the base name of the parameter as found in the archive and its full description is given in the third column.   In the second column we give the short-hand usual notation for the product. 
We note that auxiliary parameters such as flags and fitness parameters are listed in the Notes of the table. 
An exhaustive list of all combinations of APs is provided in Tables \linktosect{sec_cu8par_intro/ssec_cu8par_intro_what.html\#tab:cu8par_intro_what-parameters-class}{16.2}, \linktosect{sec_cu8par_intro/ssec_cu8par_intro_what.html\#tab:cu8par_intro_what-parameters-astrophysical-1}{16.3} and \linktosect{sec_cu8par_intro/ssec_cu8par_intro_what.html\#tab:cu8par_intro_what-parameters-astrophysical-2}{16.4} of the online documentation.

As in \gdr{3}, we retained the same field-naming structure in \gdr{4}.   
That is, each product has as a base one of the parameters under the field name column in Table~\ref{tab:cu8par_intro_what-parameters-general}, followed by an underscore "\_" and then the name of the module that is responsible for producing it.  Examples are \fieldName{classlabel_dsc}, \fieldName{teff_gspspec}, \fieldName{distance_gspphot}, \fieldName{radius_flame}, implying the classlabel parameter from the DSC module, the \teff\ from \gspspec, the distance derived by \gspphot, and the radius from the module \flame, respectively.
The exceptions to this rule are the products in the multi-dimension group-based tables which are produced by one module (\ismparams, \tgetable, \oaneuron, ...); see Table~\ref{tab:cu8tables}, third group, and products in \gaiasource.

Additional detail will follow after the module name, such as \fieldName{upper}, \fieldName{lower}, \fieldName{uncertainty}, \fieldName{calib}, \fieldName{spec}, \fieldName{model}, \fieldName{epoch}, or a combination of these, e.g. \fieldName{teff_espucd_uncertainty},  \fieldName{teff_flame_model_spec_lower}, \fieldName{rzeromag_esphs_uncertainty}, \fieldName{mh_gspspec_lower_calib}, or 
\fieldName{activityflux_t1_espcs_uncertainty}.   In general the names should be somewhat intuitive.  Short descriptions are given when hovering over the field name at the archive, while detailed descriptions are given in the link to the data model directly from the archive parameter, or by navigating to the above-mentioned tables in the online documentation.

\begin{table*}
\caption[Overview of \gdr{4} astrophysical parameters]{Astrophysical parameters published in the CU8 tables in \gdr{4} along with their field name and notation.}
\label{tab:cu8par_intro_what-parameters-general}
\centering
\begin{tabular}{lll}
 Field name & Parameter      &  Description      \\
\hline
{\tt teff} & \teff & effective temperature \\
{\tt logg} & \logg & surface gravity \\
{\tt mh} & \mh & global metallicity \\
{\tt feh} & \feh & global iron abundance \\
{\tt alphafe} & {[$\alpha$/Fe]} & global abundance of $\alpha$-elements (O, Ne, Mg, Si, S, Ar, Ca, and Ti) relative to iron \\
{\tt fem} & \ensuremath{[\rm Fe/M]} & median abundance of neutral iron ([Fe/H]=[Fe/M]+[M/H]) \\
{\tt xfe} & [X/Fe] & individual element abundance relative to iron \\
{\tt ew} & EW & equivalent width \\ 
{\tt vsini} & \vsini & projected equatorial rotational velocity\\
{\tt activityindex} & {{$\Delta\mathrm{EW}_{\mathrm{IRT}}$}} & chromospheric activity index \\
{\tt activityflux} &     $R'_{\mathrm{IRT}}$ & chromospheric activity flux \\
{\tt accrfillfactor} & $f$ & mass accretion filling factor \\
{\tt massaccrrate} & \ensuremath{\dot{{\cal M}}} & mass accretion rate \\
{\tt youthindex} & $p_y$ & youth index (for ultracool dwarfs) \\
{\tt azero} & \azero & extinction curve parameter: monochromatic extinction at 542.9~nm (\tge\ uses {\tt a0}) \\ 
{\tt a}$\lambda$ &a$_\lambda$ & extinction in \gmag, \bpmag, \rpmag, Johnson V, 2MASS J, H, Ks, and WISE W1, W1 bands \\
{\tt eXminY} & $E(X-Y)$ & reddening in \bpmag $-$ \rpmag\ or $B - V$ \\
{\tt absmag\_}$\lambda$ & M$_\lambda$ &
absolute magnitude in \gmag, J, H, Ks, W1, and W2 bands \\
{\tt rzeromag} & \ensuremath{R_{\rm 0}} & parameter used in the adopted \citet{2023ApJ...950...86G} extinction curve \\
{\tt rvmag} & \ensuremath{R_{\rm V}} & total-to-selective interstellar extinction ratio in Johnson V band \\
{\tt distance} &$d$ & distance \\
{\tt radius} &\radius & radius \\
{\tt mass} &\mass & mass \\
{\tt age} &$\tau$ & age \\
{\tt lum} &\lum & luminosity \\
{\tt evolstage} &$\epsilon$ & evolutionary stage \\
{\tt gravredshift} & $rv_{\rm GR}$ & radial velocity correction for gravitational redshift \\
{\tt bc} & \bcg & bolometric correction for \gmag-band magnitude \\
{\tt rv} & RV & radial velocity, that is, the line-of-sight spectroscopic velocity \\
{\tt classprob} & & class probabilities\\
{\tt classlabel} & & class label\\
{\tt som} & & self-organised map\\
{\tt neuron} && neuron of a self-organised map\\
{\tt spectraltype} && spectral tagging\\
{\tt p0, p1, p2} & & depth, central wavelength and Gaussian width of a DIB profile\\
{\tt dibcont\_a0/a1} & & slope and intercept of the global continuum fit to ISM spectrum\\
{\tt delta\_rv} && RV deviation from CU6 solution\\
{\tt contpolyfit} && coefficient of polynomial fit to RVS spectra used by \gspspec \\
\hline
\end{tabular}
\tablefoot{The field name as listed here is the base of all data model fields.  It is accompanied by an "\_" and then the module name; for example,  \fieldName{fem_gspspec}, \fieldName{vsini_esphs}, \fieldName{teff_espucd}, etc. Auxiliary parameters include the following field names \fieldName{flags}, \fieldName{logposterior}, \fieldName{logchisq}, \fieldName{bestlib}, \fieldName{processmode}, \fieldName{logpost_spread}, \fieldName{loglikelihood}, \fieldName{mcmcaccept}, \fieldName{num_tracers_used},        \fieldName{optimum_hpx_flag}, \fieldName{libname_gspphot}, and \fieldName{logchisq}.}
\end{table*}

\subsection{Extragalactic and outlier related parameters}
Products related to extragalactic sources comprise class probabilities of the source being a star, galaxy, or quasar, self-organised maps, class labels derived from the class probabilities and from self-organised maps, and galaxy and quasar redshift estimates. These products are found in each of the tables described below.

\subsubsection{Tables \apclass\ and \apclassir}
The \apclass\ table contains results from the modules \dsc, \uca, and \oa.  
\dsc\ provides class probabilities of the source being a star, galaxy, or quasar using six different classifiers.  The classifiers are {\fieldName{specmod}} (e.g. \linktoap{ap_class}{classprob_dsc_specmod_quasar}), {\fieldName{allosmod}}, {\fieldName{combmod}}, {\fieldName{combmodalpha}}, {\fieldName{specmodsupp}}, and 
{\fieldName{combmodsupp}} to give a total of 18 fields in addition to a proposed {\fieldName{classlabel_joint}}.  
The first three classifiers are neural networks based on (1) XP data, (2) astrometric and photometric features, and (3) a combination of both in the training algorithms.  
The latter three classifiers combine the outputs of the trained classifiers to enhance either the completeness or the purity for the extragalactic classes. 
The different \dsc models show homogeneous distributions of galaxies and quasars across the sky, with \fieldName{Combmod} prioritising completeness over \fieldName{Combmod-$\alpha$}, which favours purity.
Stellar contamination in the Galactic bulge, the Magellanic Clouds, as well as artefacts from the \gaia scanning law, are reduced via quality cuts applied to the \gaia data \citep{DR4-DPACP-273}.
The parameter \linktoap{ap_class}{flags_dsc} provides processing information and indicates if the source has been classified as an outlier.
The colour–colour distributions (\(G-G_{RP}\), \(G_{BP}-G\)) for the combined classifiers of galaxies and quasars are provided in Fig. \ref{fig:dsc_ccd_combiners}.

\begin{figure*}[htp]
    \centering
    \includegraphics[width=.80\linewidth]{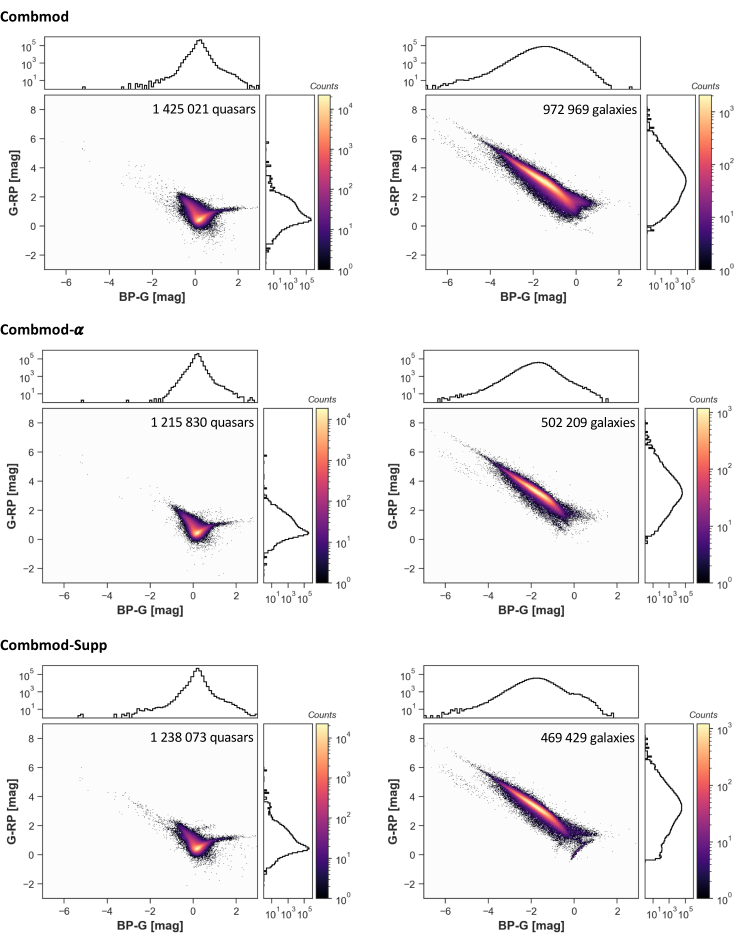}
    \caption{Colour-colour distributions of sources classified by the \dsc combined classifiers at magnitudes of $G$<20.5. 
             Predictions were obtained by selecting the class with the highest \dsc probability without imposing a threshold.
             \textit{Left}: Quasars. \textit{Right}: Galaxies. 
             Sources located in the Magellanic Clouds are excluded, and a quality cut was applied to select sources at higher latitudes $|\sin b|$>0.2 and the number of photometric observations \texttt{phot\_[bp;rp]\_n\_obs}$\geq$10.}
    \label{fig:dsc_ccd_combiners}
\end{figure*}

\dsc\ also processes both \gaia\ data and non-\gaia\ infrared data to produce the same parameters that are available in the separate \apclassir\ table.  
In addition, the sources used for the training algorithms are made available in the table \trainingdsc. 

The \uca\ module classifies sources using SOM-based models, built using three distinct training sets: stars, quasar, galaxy (encoded in \linktoap{ap_class}{som_uca_id}).  For each correctly classified source, it associates its best-matching neuron (\linktoap{ap_class}{neuron_uca_id}) along with the distance to the prototype of the neuron \linktoap{ap_class}{neuron_uca_dist}, as well as the  \linktoap{ap_class}{classlabel_uca} associated with that neuron. 
When the classification is not of high enough quality, the value of \linktoap{ap_class}{classlabel_uca} is set to ``OUTLIER'', and no other field is filled.
Other examples of \linktoap{ap_class}{classlabel_uca} are e.g. {\fieldName{GAL_Z01_02}}, {\fieldName{QSO_Z25_35}}, {\fieldName{STAR_G_LATE}}, and {\fieldName{STAR_M_EARLY}} (see Fig.~\ref{fig:oa_som_guasom} for other names).   In addition, \linktoap{ap_class}{flags_uca} provides processing information to the user.
The list of sources used to produce the training data is available in the table \traininguca.

The \oa\ module considers the outlier sources from both \dsc\ and \uca, and uses a self-organised map to group them into neurons at training time.
Similar to the \uca\ parameters, \linktoap{ap_class}{neuron_oa_id},  \linktoap{ap_class}{neuron_oa_dist}, \linktoap{ap_class}{classlabel_oa}, and \linktoap{ap_class}{flags_oa} describe the neuron ID, distance to neuron, class type, and processing flags assigned to outliers.  In addition, \linktoap{ap_class}{neuron_oa_dist_percentile_rank} indicates where the source distance lies within the distance distribution of its assigned neuron.
Further details on SOMs can be found in the online documentation, and relevant papers (see Appendix~\ref{sec:appref}).

\subsubsection{The \uca\ and \oa\ tables}
The \uca\ and \oa\ modules are based on the application of SOMs to derive a characterisation of sources from XP spectra.
\uca\ uses SOMs as classification models, while \oa\ trains all the target sources in the same SOM for observing the relationships in terms of XP spectra of the outlier sources.
Consequently, the sources that are used at the \uca\ SOM are a curated sample of instances that are used in three maps (stars, galaxies and quasars), while \oa\ processes all the outlier sources in a single SOM.

In the \ucaneuron\ table, the \linktoap{uca_neuron_information}{som_id} identifies which type of objects were used in the training: stars~(\linktoap{uca_neuron_information}{som_id} 200202507170005), galaxies~(\linktoap{uca_neuron_information}{som_id} 300202507151156) or quasars~(\linktoap{uca_neuron_information}{som_id} 400202507151051). The statistical description of these models are also referenced through different fields, e.g. number of sources in the neuron \linktoap{uca_neuron_information}{hits}, distance distributions \linktoap{uca_neuron_information}{distance_fwhm}, and the \linktoap{uca_neuron_information}{classlabel}.
This table is accompanied by the \ucaspectra\ table that provides the prototype spectrum of each neuron; \linktoap{uca_neuron_xp_spectra}{xp_spectrum_prototype_flux}.
\figref{fig:uca_gal_map} shows the \uca SOM of galaxies, together with the prototype spectra of some neurons.

\begin{figure}
    \centering
   \includegraphics[width=\linewidth]{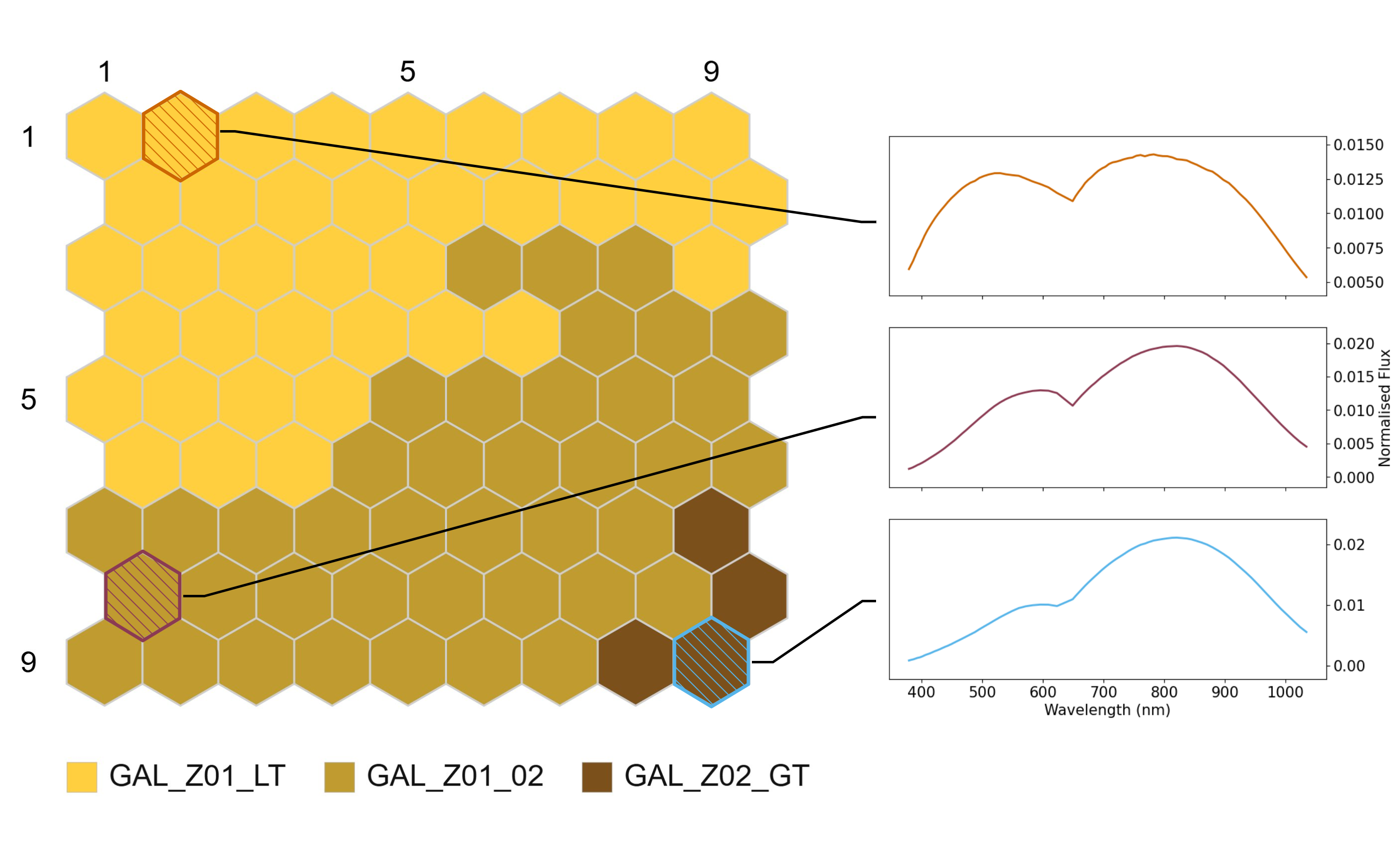}
    \caption{\uca\ galaxy SOM and prototype spectra of some neurons.}
    \label{fig:uca_gal_map}
\end{figure}

The \oaneuron\ table presents a similar structure to the \ucaneuron\ table. However, the statistical properties of each neuron also include their photometric and astrometric properties, such as \linktoap{oa_neuron_information}{bprp_colour_std_dev}, 
\linktoap{oa_neuron_information}{parallax_mean}, and 
\linktoap{oa_neuron_information}{gal_latitude_min}.
The complementary \oaspectra\ table provides the prototype spectrum of each neuron~\linktoap{oa_neuron_xp_spectra}{xp_spectrum_prototype_flux} and the spectrum of its associated template~\linktoap{oa_neuron_xp_spectra}{xp_spectrum_template_flux}.
The \oa\ SOM is illustrated in \figref{fig:oa_som_guasom}, showing the organisation of the outlier sources processed by the module.

\begin{figure}
    \centering
   \includegraphics[width=0.85\linewidth]{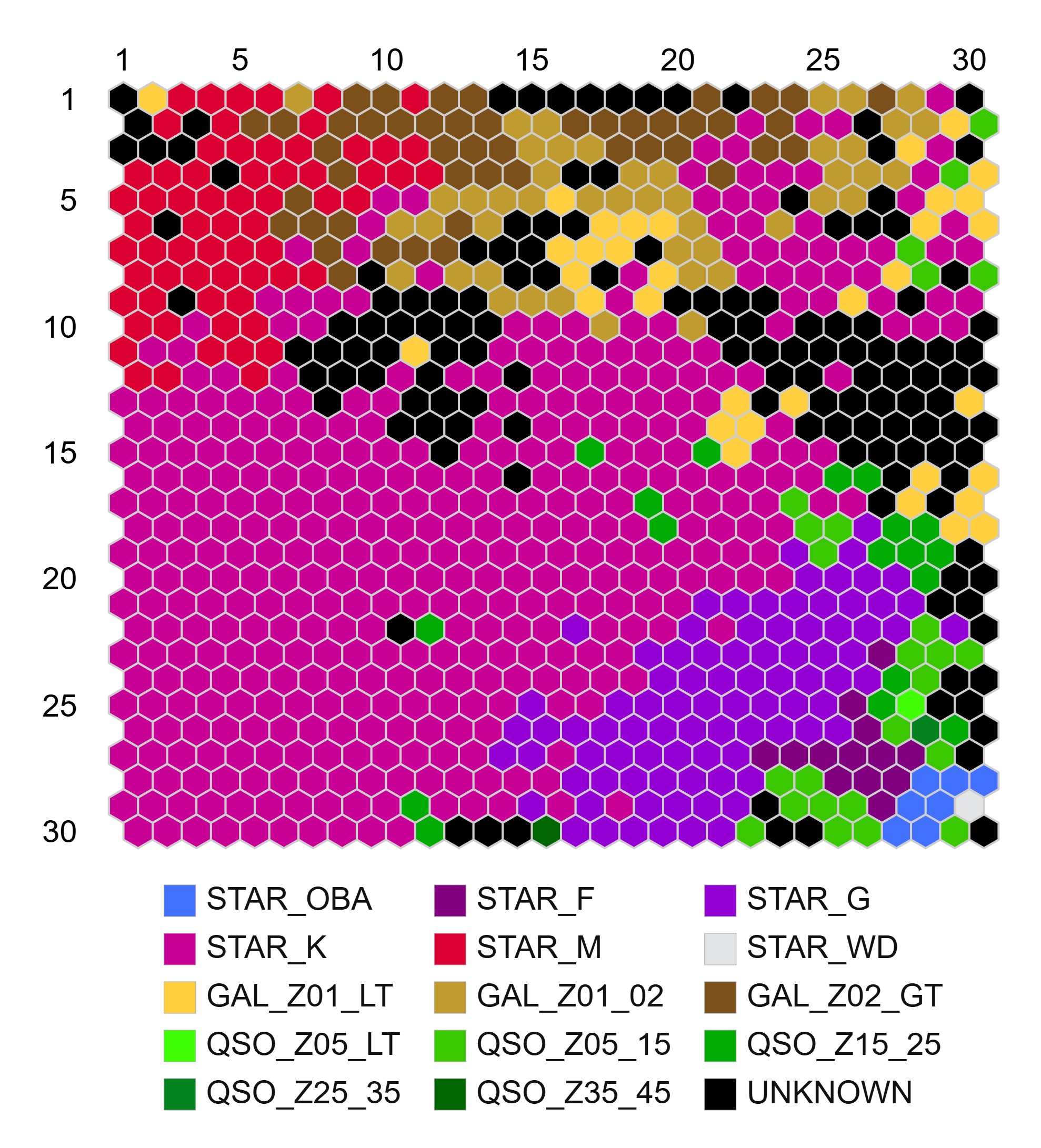}
    \caption{\oa SOM showing the templates assigned to the outlier neurons. Note that all the neurons from quality category zero to five are labelled. The neurons that were not suitable for labelling remain categorised as `\fieldName{unknown}'.}
    \label{fig:oa_som_guasom}
\end{figure}

\subsubsection{Tables \qsocandidates\,, \galcandidates\,, and \gravlens}\label{sec:catalogue-galqso}
Both the \ugc\ and \qsoc\ modules provide estimates of redshifts of galaxies and quasars, respectively. 
These parameters are published in the integrated \galcandidates\ and \qsocandidates\ tables which are shared with results from other systems within \gaia. Some  \dsc, \oa, and \uca\ results relevant to the object type are also made available in these tables.
The table \gravlens\ contains redshifts of gravitational lens candidates only from \ugc\ and \qsoc. 
GravLens aims to find strongly lensed quasars, searching for similarities amongst the BP/RP spectra and photometric time series of pairs of objects found around known and candidate quasars, as described in \cite{DR4-DPACP-206}.

The results from \qsoc\ are available in the \qsocandidates\ and \gravlens\ tables.  In particular,
the \linktoegap{qso_candidates}{redshift_qsoc} provides the redshift of the source from 
an analysis of the BP/RP spectra with $0 < z < 6.3891$.  
A second estimate of the redshift with lower probability is also provided in \linktoegap{qso_candidates}{redshiftalt_qsoc}. These parameters are accompanied by the upper and lower confidence intervals; redshift log-probabilities,  
\linktoegap{qso_candidates}{redshift_qsoc_logprob} and 
\linktoegap{qso_candidates}{redshiftalt_qsoc_logprob}; probabilities to stand within their confidence intervals, \linktoegap{qso_candidates}{redshift_qsoc_prob} and 
\linktoegap{qso_candidates}{redshiftalt_qsoc_prob}; and a zscore \linktoegap{qso_candidates}{zscore_qsoc} taking a value between 0 and 1.  A low value indicates that at least one emission line commonly found in the spectra of quasars is not present.  
Several auxiliary parameters are also available, such as the \linktoegap{qso_candidates}{ccfratio_qsoc} which is the relative value of the cross-correlation function used to derive the redshift, 
\linktoegap{qso_candidates}{flags_qsoc} which are quality indicators, and 
\linktoegap{qso_candidates}{gmag_qsoc} which gives the \qsoc-derived absolute magnitude of the quasar normalised at $z=2$.
Figure \ref{fig:qsoc_redshifts} shows the comparison of the \qsoc redshifts against the eighth version of the Milliquas quasar catalogue of \cite{2023OJAp....6E..49F} for a random subset of 10\% of the common sources. Globally, $76.7\%$ of the sources have an absolute error on the redshift that is $|\Delta z| < 0.1$ ($91.3\%$ at $G < 20$ mag). The main sources of errors are mismatches between observed and template emission lines, partially influenced by the unexpected colour of some sources, constant predictions at $z \approx 0.5$ and $z \approx 1$, where only one emission line is covered by the \bporrp spectra, and a background of false predictions at $1 \lesssim z \lesssim 2$ for sources with $G > 20.7$ mag.

\begin{figure}
    \centering
   \includegraphics[width=\linewidth]{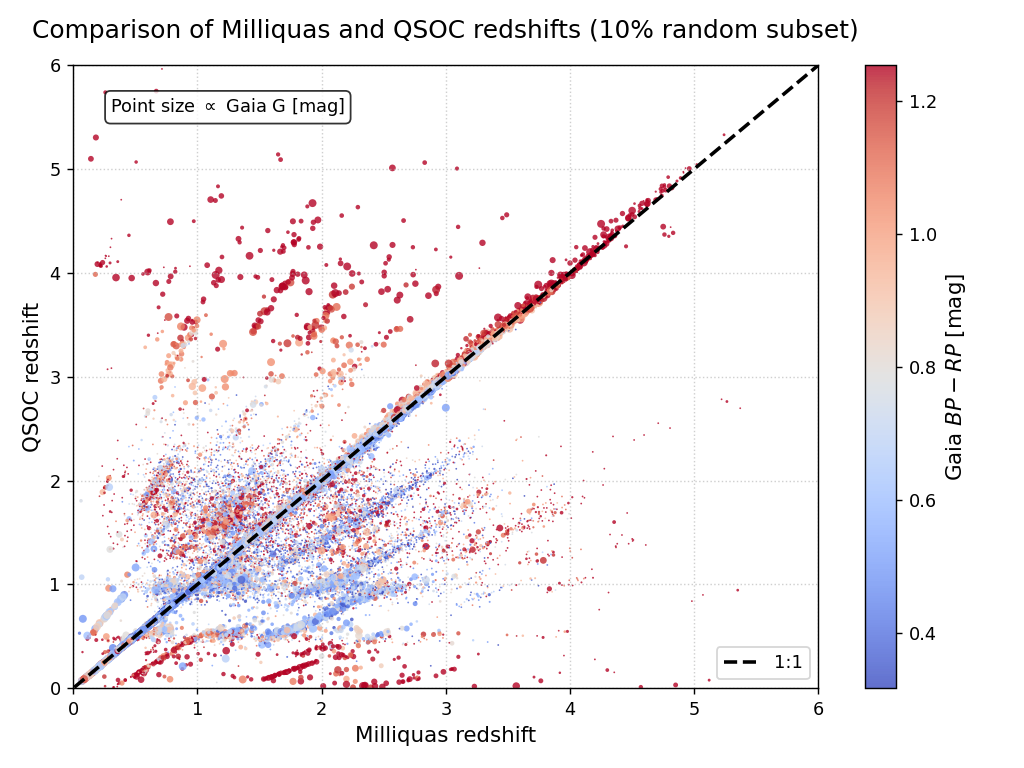}
    \caption{Comparison of Milliquas and \qsoc redshifts for a random subset of 10\% of the common sources. Points have sizes that are proportional to their G magnitudes (the brightest is bigger, with limiting values of $18 \leq G \leq 20.7$ mag) and are colour-coded by their BP-RP colour.}
    \label{fig:qsoc_redshifts}
\end{figure}

The \ugc\ module provides galaxy redshift estimates extending up to redshift 0.6, for 6.4 million  candidate galaxies. It excludes regions of high stellar density (e.g. the Galactic plane and bulge, the Magellanic Clouds, and M31).
The corresponding parameters available in the \galcandidates\ and \gravlens\ tables are \linktoegap{galaxy_candidates}{redshift_ugc}, together with the prediction limits \linktoegap{galaxy_candidates}{redshift_ugc_lower} and \linktoegap{galaxy_candidates}{redshift_ugc_upper}. These limits define a 95\% prediction interval unlike for other \apsis\ modules who use 68\%.
Figure \ref{fig:ugc_G_redshift} shows the distribution of \linktoegap{galaxy_candidates}{redshift_ugc} as a function of $G$ magnitude.   
The marginal histograms on the top and right represent the one-dimensional distributions of $G$ and \linktoegap{galaxy_candidates}{redshift_ugc}, respectively.
The majority of the sources  follow the expected trend, with fainter objects generally having higher estimated redshifts. The redshift distribution peaks at \linktoegap{galaxy_candidates}{redshift_ugc} $ \simeq0.18$. At redshifts above \linktoegap{galaxy_candidates}{redshift_ugc} $ \simeq0.35$, distinct features appear in the distribution. These are primarily associated with sources that are not genuine galaxies (e.g. misclassified stars or quasars) and with sources located in regions of relatively high interstellar extinction, where the redshifts are systematically overestimated.  

\begin{figure}
    \centering
   \includegraphics[width=\linewidth]{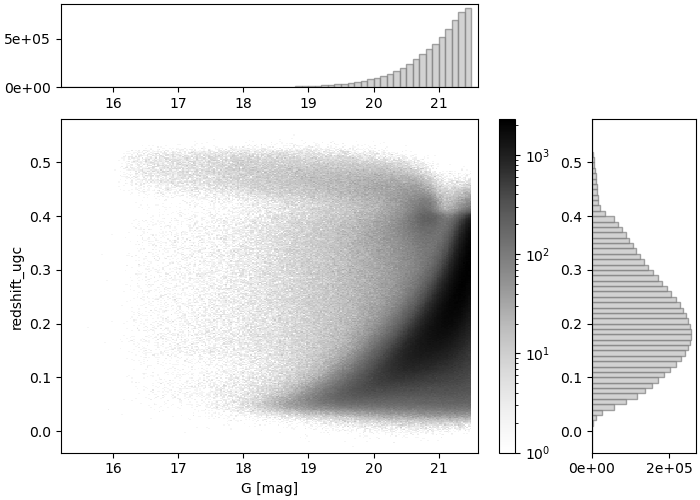}
    \caption{Density distribution of \linktoegap{galaxy_candidates}{redshift_ugc}  as a function of $G$ magnitude. The top and right panels show the corresponding marginal histograms.}
    \label{fig:ugc_G_redshift}
\end{figure}

The \gravlens\ table is an independent table that exploits the functionalities of \ugc\ and \qsoc\ and contains the unfiltered and non-validated redshifts of potential gravitational lens candidates.  Users should therefore use this table with caution. The list of sources in this table was provided directly by the Coordination Unit 4 -- extragalactic processing module {\sc GravLens} \citep{DR4-DPACP-206}, which aims to find strongly lensed quasars, searching for similarities amongst the BP/RP spectra and photometric time series of pairs of objects found around known and candidate quasars.

\subsection{Interstellar medium-related parameters}
Results produced by Apsis on the interstellar medium comprise a 2D total galactic extinction map, and a 3D Voxel-level diffuse interstellar bands map.  
In addition, many modules within CU8 provide an estimate of extinction on a source-by-source basis, but these are described in the section under stellar parameters.

\subsubsection{2D extinction maps}

\tge provides total galactic extinction maps at several HEALPix levels in the \tgetable\ table, to a maximum resolution of HEALPix 11.   Each result is associated with a given HEALPix, identified by the \linktoap{total_galactic_extinction_map}{healpix_id} for a given \linktoap{total_galactic_extinction_map}{healpix_level} with the level taking a value of between 6 and 11.
Each result provides the statistical properties of the monochromatic extinction \azero\ provided by \gspphot for a selected sample of sources in the HEALPix, such as 
\linktoap{total_galactic_extinction_map}{a0_uncertainty},
\linktoap{total_galactic_extinction_map}{a0_mean},
\linktoap{total_galactic_extinction_map}{a0_mode}. 
In addition, some processing information is available;
\linktoap{total_galactic_extinction_map}{num_tracers_used} indicates the number of sources
used for the calculation of the extinction properties of that HEALPix, 
\linktoap{total_galactic_extinction_map}{status} indicates the exit status of \tge\ processing,
and 
\linktoap{total_galactic_extinction_map}{optimum_hpx_flag} indicates if the HEALPix is the one used to fill the \tgeopttable\ table (True or False). This flag is set only for HEALPix levels 6 through 9, and indicates the smallest HEALPix at those levels that has a minimum of four extinction tracers.

The table \tgeopttable\ is a HEALPix map at level 9, filled with the values from the subset of HEALPixes flagged as optimum in \tgetable. 
We note that while this HEALPix map is at level 9, the map is at variable resolution: if a level $N<9$ HEALPix is flagged as optimum, then all level 9 subpixels in \tgeopttable\ will have the same values.  A python tool has been provided to allow the user to construct an optimum HEALPix map at any desired maximum HEALPix level (see Sect.~\ref{sec:tools}).

\subsubsection{Diffuse interstellar bands}
Results on the diffuse interstellar bands are available in the \ismparams\ and \ismspectra\ tables. The latter contain the actual spectra that were produced from the \dibspec\ processing (\linktoap{interstellar_medium_spectra}{lambda}, 
\linktoap{interstellar_medium_spectra}{flux}, 
\linktoap{interstellar_medium_spectra}{flux_uncertainty}) for each Voxel defined by 
a \linktoap{interstellar_medium_spectra}{healpix} index, and 3D space coordinates: 
\{\linktoap{interstellar_medium_spectra}{lc},
\linktoap{interstellar_medium_spectra}{bc},
\linktoap{interstellar_medium_spectra}{dc}\} defined as the central galactic longitude,
latitude, and distance of the voxel.

The parametrisation of the DIBs at {8621}\,{\AA} and {8648}\,{\AA} are available 
in the \ismparams\ table.
This parametrisation includes the {fitted (\linktoap{interstellar_medium_params}{ew8621} and 
\linktoap{interstellar_medium_params}{ew8648}) and integrated (\linktoap{interstellar_medium_params}{ew8621int} 
and \linktoap{interstellar_medium_params}{ew8648int})} EW of the DIBs, 
along with the depth {(\linktoap{interstellar_medium_params}{p08621} and \linktoap{interstellar_medium_params}{p08648})},
central wavelength {(\linktoap{interstellar_medium_params}{p18621} and \linktoap{interstellar_medium_params}{p18648})},
and {width (Gaussian for $\lambda8621$, \linktoap{interstellar_medium_params}{p28621}; Lorentzian for $\lambda8648$,
\linktoap{interstellar_medium_params}{p28648}).}
These are all accompanied by an upper and lower confidence level, e.g. 
EW \linktoap{interstellar_medium_params}{ew8621_lower}.
In addition to the DIB properties, the continuum level properties of the spectra are also provided;
the slope \linktoap{interstellar_medium_params}{dibcont_a0} and the intercept 
\linktoap{interstellar_medium_params}{dibcont_a1} of the global
continuum fit, and their lower and upper confidence levels.
Figure \ref{fig:dib-spec-spectrum} illustrates the fits to the two DIBs in a stacked ISM spectrum, from which  the above parameters are obtained.
The orange shaded region indicates the wavelength range affected by the \ion{Ca}{ii} line, which was masked during the 
fitting because of the large residuals remaining after subtraction of the \ion{Ca}{ii} feature.

\begin{figure}
    \centering
    \includegraphics[width=\linewidth]{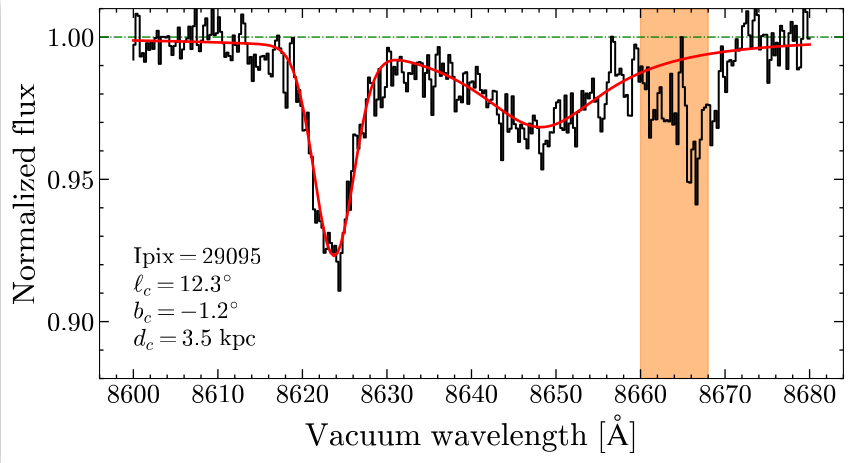}
    \caption{{Illustration of the fit to the DIBs $\lambda$8621 and $\lambda$8648 in a stacked ISM spectrum, for which the HEALPix index
    ($\rm Ipix$) and position ($\ell_c,b_c,d_c$) are indicated. The black and red lines represent the ISM spectrum and the fitted DIB 
    profiles, respectively, both normalised by the fitted linear continuum. The orange shaded region indicates the wavelength ranges 
    masked during the fitting process.}}
    \label{fig:dib-spec-spectrum}
\end{figure}

\subsection{Stellar parameters}
Stars are characterised by \apsis\ considering spectroscopic and evolutionary properties, and individual measurements of extinction and distance to the star.  
These properties are obtained from an analysis of the BP/RP,  the RVS, or both, in 
combination with photometry, astrometry, and stellar models.  
Five of the AP tables are categorised according to the type of spectra they use:
\apxp, \apxpsupp, and \apxpepoch\ provide results based on the analysis of BP/RP spectra.
The \aprvs\ and \aprvsepoch\ tables provide results based uniquely 
on the RVS spectra.  
The final three AP tables provide very specific data products; 
the \apchem\ table provides chemical abundances based on the RVS spectrum using the parametrisation from \aprvs, 
the \aphot\ provides results on stars with $7500<\teff<50000$ based on both BP/RP and RVS spectra, when available, and the \apemission\ table contains results based on photospheric or chromospheric excess characterised by either BP/RP or RVS spectra.
In addition to the above, the datalink table \mcmcsamples\ provides the Markov Chain Monte Carlo (MCMC) samples associated with 
the \apxp\ and \apxpsupp\ tables.
Here we describe the contents of each of the tables.

\subsubsection{The \apxp, \apxpsupp, \apxpepoch, and \mcmcsamples\ tables}
The \apxp\ table is the largest table containing results on stars.  It has entries for one billion objects and 
contains results from the following modules: \espucd, \espels, \gspphot\ and \flame. 

\gspphot\ provides the spectroscopic parameters \teff, \logg, \mh,  distance
and extinction parameters, and evolutionary parameters with upper and lower confidence intervals for all sources with $G<20$.  Examples include \linktoap{ap_xp}{teff_gspphot}, 
\linktoap{ap_xp}{mh_gspphot_upper}, 
\linktoap{ap_xp}{distance_gspphot_lower}, 
\linktoap{ap_xp}{ag_gspphot}, 
\linktoap{ap_xp}{ebpminrp_gspphot_upper}.  
Extinction in the following bands are also
provided: $G, V, J, H, K_s, W_1,$ and $W_2$; for example,
\linktoap{ap_xp}{av_gspphot}, 
along with interstellar reddening $E(B-V)$ in addition to \ebpminrp, 
\linktoap{ap_xp}{ebminv_gspphot}. Absolute magnitudes such as \linktoap{ap_xp}{absmag_ks_gspphot} are also available in $G, J, H, K_s, W_1,$and $W_2$.
Quality indicators such as 
\linktoap{ap_xp}{loglikelihood_gspphot},
\linktoap{ap_xp}{logposterior_gspphot},
\linktoap{ap_xp}{logpost_spread_gspphot}, and 
\linktoap{ap_xp}{mcmcaccept_gspphot} are provided to help the user make an informed 
decision on how to use these results.  
The results of \gspphot\ processing with the MARCS, A, and OB libraries are made available in the \apxpsupp\ table.  
The model providing the `best' result of the three results for each source is indicated by the field 
\linktoap{ap_xp}{libname_gspphot} in \apxp.
The parameters associated with this best model are those made available 
in the \apxp\ table (and \gaiasource), and these best parameters along with the MCMC samples are also those that have been processed 
by downstream modules (\flame, \esphs, \espels, \espcs). 
A thinned version containing 100 of the MCMC samples are available as a datalink product in the \mcmcsamples\ table.  

The \gspphot\ processing with specific priors has also been applied to extragalactic stellar sources in the LMC, the SMC, M31 and M33. A subset of the above parameters are made available in the performance verification paper tables \href{\linktodoc/Gaia_archive/chap_datamodel/sec_dm_performance_verification/ssec_dm_m31_m33_members.html}{\fieldName{gaiadr4.m31_m33_members}} and \href{\linktodoc/Gaia_archive/chap_datamodel/sec_dm_performance_verification/ssec_dm_lmc_smc_members.html}{\fieldName{gaiadr4.lmc_smc_members}}
\citep{DR4-DPACP-203}.

The \apxp\ table also contains results from the \flame\ module concerning stellar evolutionary parameters.  \flame\ processes the \apxp\ \teff, \mh, and \logg, along with astrometry and photometry to derive the observationally derived properties of luminosity (\lum), radius, and 
radial velocity correction for the gravitational redshift, e.g. 
\linktoap{ap_xp}{lum_flame}, 
\linktoap{ap_xp}{radius_flame_lower}, 
\linktoap{ap_xp}{gravredshift_flame_upper}. 
In addition the bolometric correction that is used to evaluate the \lum\ is also provided \linktoap{ap_xp}{bc_flame}.
Using 
\linktoap{ap_xp}{lum_flame}, 
\linktoap{ap_xp}{teff_gspphot}, 
\linktoap{ap_xp}{logg_gspphot}, 
\linktoap{ap_xp}{mh_gspphot}, the model-dependent quantities 
\linktoap{ap_xp}{mass_flame}, 
\linktoap{ap_xp}{age_flame},  
\linktoap{ap_xp}{evolstage_flame} (evolutionary stage) and their uncertainties are inferred.  
The model values of \lum, \teff, \mh, and \logg, are also made available to the user to help evaluate the quality of the result, e.g. 
\linktoap{ap_xp}{lum_flame_model}, 
\linktoap{ap_xp}{logg_flame_model_upper}, and \linktoap{ap_xp}{teff_flame_model_upper},
along with the \linktoap{ap_xp}{logposterior_flame} and some quality and processing information
\linktoap{ap_xp}{flags_flame}. 
Results for $G<19$ are available to the user.
A HR diagram using \flame\ and \gspphot\ parameters is shown in Fig.~\ref{fig:hrdiag-xp} using a random selection of 1\,000\,000 sources, shown by the background grey shaded regions.  The foreground coloured diagram is obtained by imposing \fieldName{flags_flame LIKE '0___'} which is a filter uniquely on quality of input data.

\begin{figure}
    \centering
    \includegraphics[width=0.95\linewidth]{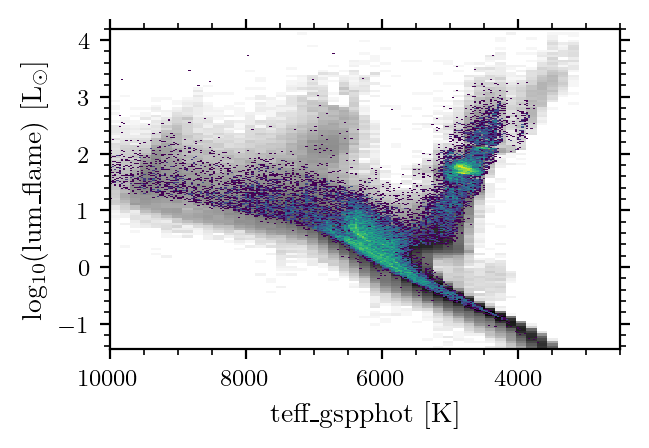}
    \caption{Hertzsprung–Russell diagram using the \fieldName{ap_xp} table and a random sample of 1\,000\,000 sources (grey).  The foreground coloured diagram was obtained by filtering on \fieldName{flags_flame}.}
    \label{fig:hrdiag-xp}
\end{figure}

The two properties 
\linktoap{ap_xp}{radius_gspphot}, and 
\linktoap{ap_xp}{radius_flame} were derived in entirely independent manners. The former is associated with the distance to the target using the scale of the BP/RP spectra (similar to measuring an angular diameter), while the latter was derived from the Stefan-Boltzmann law.
Additionally, the mass and age properties from the \gspphot\ and \flame\ processing have been derived in an entirely independent way.  For \gspphot\ stellar evolution models are used in an initialisation step and then the associated spectroscopic parameters are used to obtain the closest BP/RP model spectrum from which the loglikelihood is evaluated.
For \flame\ the mass and age are inferred using derived physical properties \citep{DR4-DPACP-238}.

The \espels\ module provides spectral-typing and \halpha\ characterisation of sources to $G<18.3$, and these are also available in the \apxp\ table.
Identifying emission line stars can help to better understand the occurrence of certain peculiar stellar classes such as T Tauri stars and Be stars.
Both \linktoap{ap_xp}{spectraltype_espels_flags} and 
\linktoap{ap_xp}{spectraltype_espels_processingmode} provide quality and processing information concerning the analysis of \linktoap{ap_xp}{spectraltype_espels}, with the spectral type taking values of \fieldName{UCD}, \fieldName{M}, \fieldName{K}, \fieldName{G}, 
\fieldName{F}, \fieldName{A}, \fieldName{B}, 
\fieldName{O}, \fieldName{AGBC} (carbon-rich AGB stars), and \fieldName{WD} (white dwarf).
The pseudo-EW of the \halpha\ line is computed from the RP spectrum 
\linktoap{ap_xp}{ew_espels_halpha}, along with its \linktoap{ap_xp}{ew_espels_halpha_uncertainty}.
A probability value is also provided indicating if  \halpha\ is in 
emission \linktoap{ap_xp}{ew_espels_halpha_probability}.
Additional parameters such as 
\linktoap{ap_xp}{ew_espels_halpha_model} give a predicted no-emission model value and it is 
based on synthetic spectra and on the APs from \gspphot.
Because \linktoap{ap_xp}{ew_espels_halpha_model} does not include any emission, by subtracting it from \linktoap{ap_xp}{ew_espels_halpha}, 
provides an estimate of the flux excess in the \halpha\ domain and  it compensates  for the biases introduced by strong molecular bands at $\teff < 5000 \mathrm{K}$.

The UCDs are stars defined with 1000 K $<\teff<2700$ K, and the following parameters produced by \espucd\ are available for approximately 1.7 million sources in the \apxp\ table; its \teff\ 
\linktoap{ap_xp}{teff_espucd}, 
\linktoap{ap_xp}{teff_espucd_uncertainty}, an indicator of pre-main-sequence status
\linktoap{ap_xp}{youthindex_espucd}, and quality flags 
\linktoap{ap_xp}{flags_espucd}, with flags of 0, 1, 2, and 3, where 0 is the best quality.   The stars with flag 3 have a high contamination and are included only for completeness.  
Figure \ref{fig:espucd-teff_hist-parallax-G} shows the histogram of \linktoap{ap_xp}{teff_espucd} for quality classes 0, 1, and 2 (note the log scale), 
together with the distribution of \teff\ in a $\varpi$--$G$ diagram. In addition, a subset of 8796 UCDs was also processed on an epoch-based level
to provide a time series of \teff\ and \halpha\ EW.
 These parameters are \linktoap{ap_xp_epoch}{teff}, \linktoap{ap_xp_epoch}{teff_uncertainty}, \linktoap{ap_xp_epoch}{ew_halpha}, and \linktoap{ap_xp_epoch}{ew_halpha_uncertainty}, and are
available in the \apxpepoch\ table (see Fig.~\ref{fig:apxp_epoch}).

\begin{figure}
    \centering
    \includegraphics[width=\linewidth]{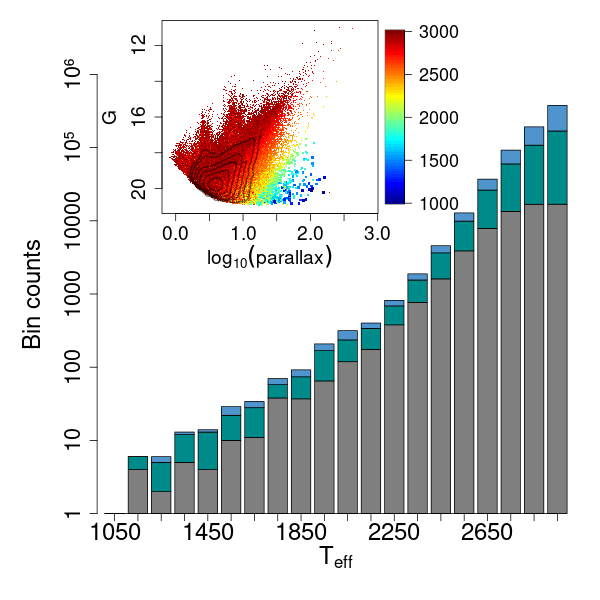}
    \caption{Histogram of \teff\ estimates produced by the \espucd\ module. Grey represents quality class 2; green, quality class 1; and blue, quality class 0. The inner plot represents the (log) parallaxes and apparent magnitudes $G$, colour-coded by the \espucd\ \teff\ estimate.}
    \label{fig:espucd-teff_hist-parallax-G}
\end{figure}

\subsubsection{\aprvs\ and \aprvsepoch}
The \teff, \logg, \mh, and \alphafe\ properties are provided by \gspspec\ from the processing of RVS spectra for a total of 36 million sources with $G < 15.3$.  
For the results for the Matisse-Gauguin algorithm, they are provided in two forms: the values from the raw processing, and the values after calibration of the parameters.  The calibration details are provided in \cite{DR4-DPACP-265}, with further details available in \cite{LL:PAP-002} and \cite{LL:PAP-001}.
Typical examples of the fields available are 
\linktoap{ap_rvs}{teff_gspspec}, 
\linktoap{ap_rvs}{mh_gspspec_lower}, 
\linktoap{ap_rvs}{alphafe_gspspec_calib}, 
\linktoap{ap_rvs}{logg_gspspec_lower_calib}.   
The results from the ANN processing are also available in this table and these are distinguished
from the main algorithm by the additional \fieldName{ann} in their field names, e.g. 
\linktoap{ap_rvs}{teff_gspspec_ann}, 
\linktoap{ap_rvs}{mh_gspspec_ann_lower}, 
\linktoap{ap_rvs}{logg_gspspec_ann_upper}.
For both algorithms flags are also provided, and their details
are given in the \linktosect{sec_cu8par_apsis/ssec_cu8par_apsis_gspspec.html}{online documentation Sect.~16.3.4} \citep[see also][Sect. 6]{LL:PAP-002}  and an example use case is given in one of the notebooks made available to the public (see Sect.~\ref{sec:notebooks}).
Kiel diagrams illustrating all results and high quality results from the calibrated parameters and the ANN parameters are shown in Fig.~\ref{fig:kiel-gspspec}.

In addition to the main spectroscopic parameters, \gspspec\ also provides the information required for rescaling the continuum level of the published RVS spectrum to match that of the reference synthetic spectrum. Such renormalisation is achieved by multiplying the input spectrum flux by a polynomial in wavelength, whose N-th power term has associated the coefficient \fieldName{contpolyfitN_gspspec} available in the \textit{Gaia} Archive, including \linktoap{ap_rvs}{contpolyfit0_gspspec} and
\linktoap{ap_rvs}{contpolyfit1_gspspec}. These coefficients resulted from the subsequent comparisons of the observed and synthetic spectral fluxes performed after each iterative update of the atmospheric parameters. We refer to \citet{2020A&A...639A.140S} and \citet{DR3-DPACP-186} for further details of this procedure.

\begin{figure}
    \centering
    \includegraphics[width=1.0\linewidth]{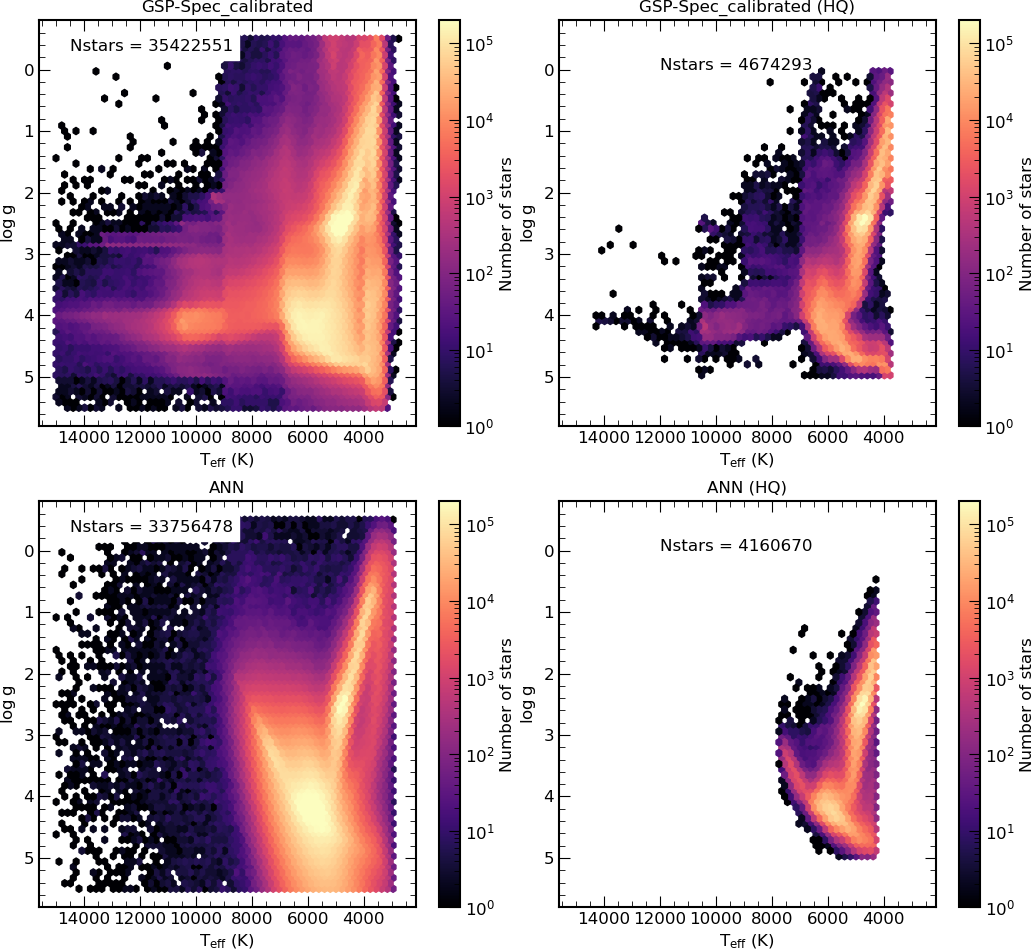}
    \caption{Kiel diagram illustrating the calibrated \teff\ and \logg\ from \gspspec\ MATISSE (top) and ANN (lower) algorithms.  \textit{Left panels}: Non-filtered results. \textit{Right panels}: Results for which the \gspspec\ flags are zero in the first eight characters, indicating high-quality sources. Some discontinuities in the Kiel diagram of the calibrated GSP-Spec parameters are due to transitions between different calibration regimes \citep[see Sect. 3 in ][]{LL:PAP-002}. } 
    \label{fig:kiel-gspspec}
\end{figure}

The Matisse-Gauguin algorithm additionally processes time series of Cepheids and RR Lyrae in order to derive the same spectroscopic parameters as mentioned above on an epoch-by-epoch basis.  These results are available in the \aprvsepoch\ table, and are labelled as above, e.g. \linktoap{ap_rvs_epoch}{teff_gspspec}, and 
\linktoap{ap_rvs_epoch}{fem_gspspec_lower}.   The mean properties of these 
individual time series parameters are given in the \aprvs\ table as e.g. \linktoap{ap_rvs}{teff_gspspec_epoch_mean}, 
\linktoap{ap_rvs}{logg_gspspec_epoch_std}, 
\linktoap{ap_rvs}{mh_gspspec_epoch_ntransits}.  
Several chemical elements are also available in the \aprvsepoch\ table (see Sect.~\ref{sec:apchem} for details on these fields and associated parameters). 
In addition the mean and standard deviation of the radial velocity from the \gspspec\ epoch processing are derived,  
\linktoap{ap_rvs}{rv_gspspec_epoch_mean} and \linktoap{ap_rvs}{rv_gspspec_epoch_std}.  
Auxiliary parameters are also available in both \aprvs\ and \aprvsepoch, such as 
\linktoap{ap_rvs}{logchisq_gspspec} and \linktoap{ap_rvs}{logchisq_gspspec_epoch_mean}.

Results on evolutionary parameters  (luminosity, mass, age, etc.) from the \flame\ module based on processing the calibrated \teff, \mh, \logg, from \gspspec\ are  also available in the \aprvs\ table for a total of 30 million sources.
The parameter names are identical to those provided in the \apxp\ table, with the exception that they have an additional \fieldName{spec} e.g. \linktoap{ap_rvs}{radius_flame_spec}, 
\linktoap{ap_rvs}{mass_flame_spec_lower}, \linktoap{ap_rvs}{lum_flame_model_spec}.
The \flame\ processing of the \gspspec\ parameters was performed with a non-final version of the calibrated atmospheric parameters, and therefore the results for a few sources could be incoherent.   
As the theoretical observables associated with the optimal evolution models are also published for \flame, e.g. \linktoap{ap_rvs}{logg_flame_model_spec}, \linktoap{ap_rvs}{teff_flame_model_spec}, one can use these as additional quality critera by comparing them with the (input)  atmospheric parameters that are estimated directly from the RVS spectra such as \linktoap{ap_rvs}{logg_gspspec_calib}.

\subsubsection{\aphot}
The contents of the \aphot\ table 
are produced by the \esphs\ module which analyses only the \linktoap{ap_xp}{spectraltype_esphs} classified as \fieldName{O}, \fieldName{B}, or \fieldName{A}.
It processes both the BP/RP and RVS spectra, when available, and in some cases the photometry and apparent magnitude (see \linktoap{ap_hot}{processmode_esphs} for details). 
It produces the  spectroscopic parameters 
\linktoap{ap_hot}{teff_esphs}, 
\linktoap{ap_hot}{logg_esphs}, 
\linktoap{ap_hot}{feh_esphs}, 
\linktoap{ap_hot}{vsini_esphs}, 
and extinction parameters
\linktoap{ap_hot}{ag_esphs}, 
\linktoap{ap_hot}{azero_esphs}, 
\linktoap{ap_hot}{av_esphs}, 
\linktoap{ap_hot}{ebpminrp_esphs}, 
\linktoap{ap_hot}{ebminv_esphs}, 
\linktoap{ap_hot}{rzeromag_esphs}, 
\linktoap{ap_hot}{rvmag_esphs}, 
and their uncertainties.   A quality flag is also
available 
\linktoap{ap_hot}{flags_esphs}, with the best quality results
available for the values of \fieldName{0} or \fieldName{1}.  If it does not take one of these values, then some processing information is available, such as convergence issues  or non-realistic 
AP values.

\subsubsection{\apemission}
The \apemission\ table contains the APs of emission-line or active stars.  These were derived by the \espcs\ and the \espels\ module.

When significant emission was detected in the BP/RP spectrum of a star, the \espels\ module provides probabilities that it belongs to one of the following stellar classes: Be star, Herbig Ae/Be star,
planetary Nebula, active M dwarf star, 
T Tauri star, Wolf-Rayet star of type WC, 
or Wolf-Rayet star of type WN, e.g. 
\linktoap{ap_emission}{classprob_espels_wcstar}, 
\linktoap{ap_emission}{classprob_espels_bestar}, 
\linktoap{ap_emission}{classprob_espels_pne}.
When estimated, these values are combined to assign the \linktoap{ap_emission}{classlabel_espels}, which can be:
{\fieldName{beStar}}, 
{\fieldName{HerbigStar}}, 
{\fieldName{PlanetaryNebula}}, 
{\fieldName{RedDwarfEmStar}}, 
{\fieldName{TTauri}}, 
{\fieldName{wC}}, or
{\fieldName{wN}}. 
Here, \fieldName{RedDwarfEmStar} represents what are typically known as dMe stars. 
The quality of the classlabel is given by the \linktoap{ap_emission}{classlabel_espels_flag} field. To illustrate this, we present the BP/RP spectra of a few emission-line stars identified by the module in Fig.\,\ref{fig:espels.spectra.probs}. 
In each panel the \linktoap{ap_emission}{classlabel_espels}
is shown with \linktoap{ap_emission}{classlabel_espels_flag} in parenthesis.   The individual probabilities along with the class label according to SIMBAD \citep[CDS, ][]{2000AAS..143....9W,cds2000} are also shown.  
One can see that the classification and quality flag agree with the known literature value. 
Due to a processing bug, a small  fraction of the targets were not processed and are therefore not available in \aphot.  A complementary table has been made available for the missing sources (see Sect.~\ref{sec:knownissues} for details).  
This is the case for the   
source 2034096172116995712 in the second panel of 
Fig.\,\ref{fig:espels.spectra.probs}.

\begin{figure}
    \centering
    \includegraphics[width=0.95\linewidth]{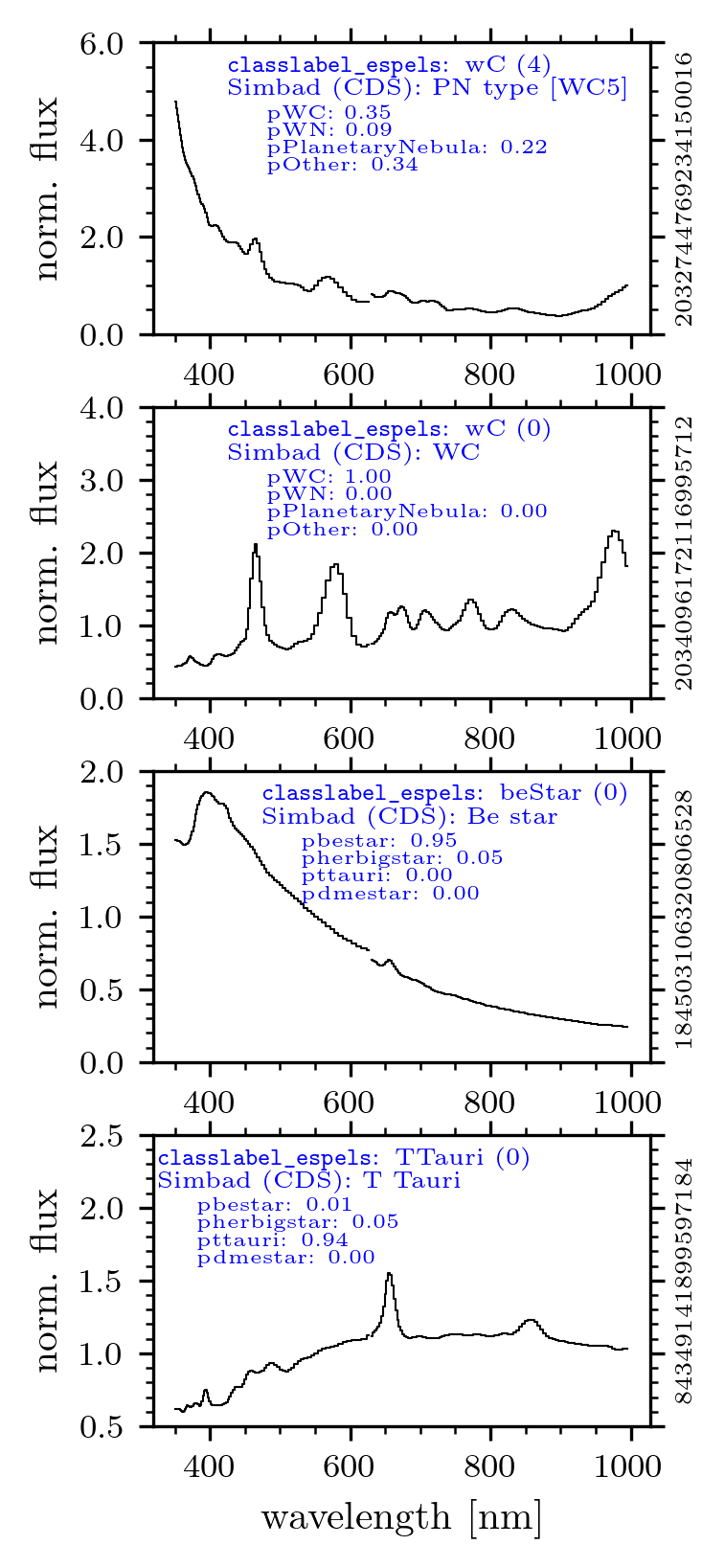}
    \caption{BP/RP spectra of emission-line stars identified by \espels. The flux was divided by the full mean instrument response provided by \smsgen, then normalised at $\lambda = 550~ \mathrm{nm}$. For each case, we provide the \linktoap{ap_emission}{classlabel_espels} with the quality flag value in parenthesis, the Simbad (CDS) main object type label, and the probabilities used to assess the quality of the classification. The target source\_id is shown in the lower-left corner of the panels.
    }
    \label{fig:espels.spectra.probs}
\end{figure}

An estimate of chromospheric activity from the Ca IR triplet in the RVS spectrum can also be found in the \apemission\ table.  
In particular the 
\linktoap{ap_emission}{activityflux} and the related
\linktoap{ap_emission}{activityindex} are provided.  
The flux is defined as the excess flux of the Ca triplet  
with respect to the purely photospheric value with the spectrum
computed in radiative equilibrium, while the index gives the excess EW factor in the core of the Ca II triplet.
The activity indices and fluxes are computed in all of the three individual lines in the RVS spectrum, and also
by assuming three separate sources of APs (\gspphot, \gspspec, and \espcs), to give a total of 9 individual estimates of 
both, along with their uncertainties, e.g. \linktoap{ap_emission}{activityflux_t1_spec}, \linktoap{ap_emission}{activityflux_t2_phot} and \linktoap{ap_emission}{activityindex_t3_espcs}.
From the nine different measurements, one global estimate is provided in 
\linktoap{ap_emission}{activityflux} and \linktoap{ap_emission}{activityindex}.  
The APs from \gspphot\ and \gspspec\ are provided in the \apxp\ and \aprvs\ tables, while the 
AP estimates  from \espcs\ and their upper and lower confidence intervals are available in the \apemission\ table as 
\linktoap{ap_emission}{teff_espcs} and 
\linktoap{ap_emission}{logg_espcs_lower}.  

An estimate of mass accretion for T Tauri stars using the BP/RP spectra is also available in \apemission.  T Tauri stars are low-mass pre-main-sequence stars undergoing mass accretion from their circumstellar disks.
They are characterised in terms of atmospheric properties producing \linktoap{ap_emission}{teff_espcs}, 
\linktoap{ap_emission}{logg_espcs}, and 
\linktoap{ap_emission}{feh_espcs}.
By simulating magnetospheric accretion on MARCS spectra, the 
mass accretion rate, \linktoap{ap_emission}{massaccrrate_espcs}, 
the  
accretion-column filling factor, \linktoap{ap_emission}{accrfillfactor_espcs}, 
and $A_0$ are derived, \linktoap{ap_emission}{azero_espcs}.
\espcs\ prioritises completeness over purity, and therefore many non-T Tauri targets have also been analysed by this module and have available accretion parameters.  
A tool has been developed that
exploits  \linktoap{ap_xp}{teff_gspphot} 
and \linktoap{ap_emission}{teff_espcs} to estimate 
the probability that the source is in fact a T Tauri (see Sect.~\ref{sec:tools}).  Figure~\ref{fig:espcs} shows two regions in the sky with known T Tauri stars according to the SIMBAD (CDS) database.  These are represented by the open circles.  Overplotted are the results from \apemission\ with a probability of more than 0.1 of being T Tauri and for which a mass accretion rate has been estimated.  The rate is colour-coded in both figures.

\begin{figure*}
    \centering
 \includegraphics[width=0.48\linewidth]{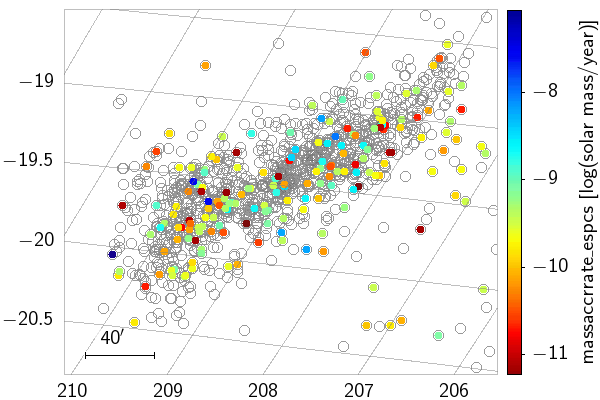}
 \includegraphics[width=0.48\linewidth]{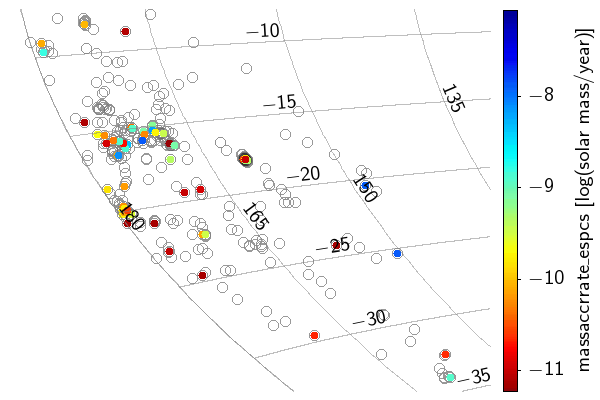}
    \caption{Aitoff galactic projections showing galactic latitude and galactic longitude (in degrees) and the Orion (\textit{left}) and Taurus (\textit{right}) regions with known T Tauri stars, according to the SIMBAD database (open circles). Colour symbols represent the sources for which \espcs\ also detects these stars as T Tauri stars with a probability $> 0.1$.  The colour-code represents the 
    mass accretion rate as derived by \espcs.}
    \label{fig:espcs}
\end{figure*}

\subsubsection{\apchem}\label{sec:apchem}
The \apchem\ table contains elemental abundances derived from the RVS spectra by \gspspec.
These abundances have been derived after fixing the \teff, \logg, \mh, and \alphafe\ at the values given in the
\aprvs\ table.
The following set of abundances with respect to iron are available: 
N, Na, Mg, Al, Si, P, S, Cl, K, Ca, Ti, Cr, Ni, Sr, Zr, Ce, Nd, Sm, Hf, 
in addition to iron relative to total metals for the iron I and II lines 
\linktoap{ap_chem}{fem_gspspec}, 
\linktoap{ap_chem}{feiim_gspspec}. 
For each source only a subset of the abundances is available, and this
is for up to approximately 3.3 million sources. 
Each elemental abundance has up to nine parameters associated with it.  These are the value of 
the abundance as produced by the nominal processing and its upper and lower confidence intervals, e.g. 
\linktoap{ap_chem}{sife_gspspec}, 
\linktoap{ap_chem}{sife_gspspec_lower}, 
\linktoap{ap_chem}{sife_gspspec_upper},
along with calibrated abundances performed during post-processing,
\linktoap{ap_chem}{sife_gspspec_calib}, 
\linktoap{ap_chem}{sife_gspspec_calib_lower}, 
\linktoap{ap_chem}{sife_gspspec_calib_upper},
the number of lines used to calculate the abundance, 
\linktoap{ap_chem}{sife_gspspec_nlines}, 
the scatter associated with the individual line measurements
\linktoap{ap_chem}{sife_gspspec_linescatter}, and
a minimum value of the abundance that can be measured considering all measured lines
\linktoap{ap_chem}{sife_gspspec_ulim}.
A technical issue with the table has been detected concerning the calibrated abundances (see Sect.~\ref{sec:knownissues} for details).

In addition to the elemental abundances measured on the mean RVS spectra,
some abundances were also measurable on the epoch spectra that were processed by \gspspec.
The individual values are available in the \aprvsepoch\ table while the mean and standard deviation of the epoch values are published in the \apchem\ table, for example, 
\linktoap{ap_chem}{nfe_gspspec_epoch_mean} and 
\linktoap{ap_chem}{nfe_gspspec_epoch_std}.
There are on the order of between 50 and 200 sources with these values.

\subsubsection{Auxiliary parameters}
To help use the parameters described in the above tables, a number of auxiliary 
parameters are also available concerning quality and processing information.
For the qualitative description of the reliability of the results, several modules publish
a flag.  These are 
\linktoap{ap_rvs}{flags_gspspec}, 
\linktoap{ap_rvs}{flags_gspspec_ann}, 
\linktoap{ap_xp}{flags_flame}, 
\linktoap{ap_rvs}{flags_flame_spec}, 
\linktoap{ap_class}{flags_dsc}, 
\linktoap{ap_class}{flags_oa}, 
\linktoap{ap_emission}{flags_espels_classlabel}, 
\linktoap{ap_xp}{flags_espels_spectraltype}, 
\linktoap{ap_xp}{flags_espels_halpha}, 
\linktoap{ap_hot}{flags_esphs}, 
\linktoap{ap_xp}{flags_espucd},
\linktoap{interstellar_medium_params}{flags8621},  and 
\linktoap{interstellar_medium_params}{flags8648} (DIB), 
\linktoap{oa_neuron_information}{quality_category} (OA), 
and \linktoap{total_galactic_extinction_map}{optimum_hpx_flag} (TGE).  
Quantitative quality information is available in the fields 
\linktoap{ap_xp}{logposterior_gspphot}, 
\linktoap{ap_xp}{loglikelihood_gspphot}, 
\linktoap{ap_xp}{mcmcaccept_gspphot}, 
\linktoap{ap_xp}{logpost_spread_gspphot}, 
\linktoap{ap_rvs}{logchisq_gspspec}, 
\linktoap{ap_rvs}{logchisq_gspspec_ann}, 
\linktoap{ap_rvs}{logchisq_gspspec_epoch_mean}, 
\linktoap{ap_rvs}{logchisq_gspspec_epoch_std}
\linktoap{ap_xp}{logposterior_flame}, and
\linktoap{ap_rvs}{logposterior_flame_spec}. 
Finally,  processing information is found in 
\linktoap{ap_xp}{libname_gspphot}, 
\linktoap{ap_xp}{spectraltype_espels_processmode}, 
\linktoap{ap_hot}{processmode_espels}, 
and \linktoap{total_galactic_extinction_map}{num_tracers_used} (TGE).

\section{Uses, limitations, and tools}\label{sec:uses}

The APs have been scientifically validated by the providers of the data, their teams, the CU8 team, and the CU9 team \citep[\textit{Gaia} Archive and Validation, ][]{DR4-DPACP-215}.   The accompanying paper \citep{DR4-DPACP-245} describes this validation in detail, and the online documentation provides further supporting material, in particular \href{\linktodoc/Data_analysis/chap_cu8par/sec_cu8par_validation/}{Chapter 16.4}.   
Scientific validation implies that the data have been cross-checked against other modules either within \apsis\ or within the \gaia\ DPAC, and the agreement and disagreements are understood.   The data have also been checked against many external catalogues to ensure that the data products make sense.  The data produced within \apsis\ will not reproduce results from other surveys, nor are they intended to do so, except in the case of providing calibrated parameters for \gspspec.  The external surveys are used to qualify the overall quality of the data, and to understand differences and biases.   
Further examples of validation concern the use of samples of stars with similar characteristics such as solar analogues or cluster members.  These are used to evaluate specific parameters and to inform users where results may differ.  

As a result of this scientific validation, there are several possibilities;  if we found that the module does not perform correctly in a specific parameter space these data most likely have been removed during post-processing and are therefore not available in the archive.  Removing data may mean that parameter gaps exist.  Some modules choose not to remove results that may seem incoherent.   It is important to note that what one considers an incoherent result is likely due to the source not adhering to the assumptions in the models, for example, a binary, a variable, and an exotic object. Secondly, flags are used to give a first impression of the quality of the data.  If flags are published, then the user should read and understand the flags and then use the data as they seem appropriate to their science case.   Other quality indicators are also available such as fitness parameters, or published associated model parameters.  These can also be used to judge the usefulness of a parameter for a specific science case.    
Here in this section we aim to give a general overview of how to use the data and what are the known limitations.
Links to known issues, useful tools and datasets are also provided.

\subsection{Uses and limitations}\label{sec:useslimitations}
The APs in \gdr{4} can be used in many ways.   As the catalogue is a non-biased all-sky catalogue of APs, it
is an important source of information to many users.  
Some users may use the catalogue as selection criteria, e.g. search for O and B stars within a certain distance, or look for the brightest, highest quality solar-like stars within the PLATO field-of-view.  Such uses of the catalogue may not require more than reading the parameter description, and perhaps a flag.  
If one would like to use the APs as is given in the archive either on a particular source or in a statistical sense, then we encourage the users to have a minimal understanding of how the parameters were derived and any caveats they should be aware of (see Sect.~\ref{sec:apsis} and Table~\ref{tab:onlinedocuses}).   The latter also provides in the third column a direct link to the uses and limitations for each module in the online documentation.
One should also refer to the accompanying paper \cite{DR4-DPACP-245} on scientific validation for a general understanding of the performance of the parameters and modules.  

Users are also encouraged to look at the quality of the input data to the module producing the parameter.  A spectrum with a poor signal-to-noise ratio will most likely return products with poor quality or very large error bars.  Examples of such parameters are \fieldName{rvs_spec_sig_to_noise} or   
\fieldName{phot_g_mean_flux_over_error} in \gaiasource, or the corresponding \allsourcephotometry\ or \allsourcervs\ tables. In addition, a source known to be of variable type (pulsating star or multiple systems) or objects that are not meant to be analysed by \apsis, for example white dwarfs, will also likely return parameter values that are incorrect.  One could explicitly query on the AP tables while also checking the \fieldName{phot_variable_type} or \fieldName{non_single_star} in the \allsourceflags\ table.   Likewise if a source is classified as a likely extragalactic object, and one is looking for stars, then one could check the 
\qsocandidates\ or \galcandidates\ tables, or the class probabilities of extragalactic objects in the \apclass\ table. 
It is also known that there is a spatial limitation that depends on the data type (astrometry, spectra, etc.), and therefore objects in crowded regions are more difficult to process and are often contaminated. Hence they should be used with caution. 
The team have made available a series of notebooks showing typical queries and uses of flags (see Sect.~\ref{sec:tools}).

\subsection{Known issues with the results}

In addition to the general guidelines explained above, some specific issues have been found with the data that users should be aware of (see \citet{DR4-DPACP-215}). In the following, we summarise the issues known to us today (see also the specific section on uses and limitations for each module, Table~\ref{tab:onlinedocuses}).

\begin{itemize}
    \item Unexpected high values of \ag\ for some nearby stars have been found in the \gspphot\ results in \apxp, and the stellar parameters should be treated with caution (distances do not seem to be much affected).  
    The origin of this issue is not yet confirmed, but convergence issues with the parameters can be seen, and these sources therefore have very poor \fieldName{logposterior_gspphot} values. We thus recommend filtering stellar parameters from \gspphot\ and \flame\ using a value around --15000 or to be more conservative --10000.  One should likewise filter on the \flame\ results in \aprvs\ with this same filter.  This issue only seems to affect more nearby sources.
    \item  Some specific regions of high extinction in the second quadrant close to the plane show metallicities that are spatially correlated with the extinction in \apxp. These  metallicities should  be taken with caution. 
    \item For very low \teff\ ($< 3000$ K), there is little information in the RVS spectra concerning \mh\ and \logg, and while \teff\ is reliable, the latter need caution.
\end{itemize}

\subsection{Known issues in the catalogues }
\label{sec:knownissues}

During the technical preparation of the archive some issues have been found with some parameters in the archive tables.  Here we list those that we are aware of as of today concerning the AP tables.  Users should regularly check the \href{https://www.cosmos.esa.int/web/gaia/dr4#knownissues}{gaia cosmos  known issues webpage}\footnote{\tiny \url{https://www.cosmos.esa.int/web/gaia/dr4\#knownissues}} for any newly discovered issues.

\href{https://www.cosmos.esa.int/web/gaia/dr4#knownissues}{Issue with the time stamps in \apxpepoch\ and \aprvsepoch.}  The time stamp in the \apxpepoch\ and \aprvsepoch\ tables incorrectly provides the onboard mission time (OBMT) in nano-seconds instead of the barycentric coordinate time (TCB) in days since 2010.  A function is provided at the above link to obtain TCB.

\href{https://www.cosmos.esa.int/web/gaia/dr4#knownissues}{Issue with \fieldName{ew_halpha} and \fieldName{ew_halpha_uncertainty} in \apxpepoch.}  
An issue occurred during the \espucd\ post-processing by which the values of \fieldName{ew_espucd_halpha} and \fieldName{ew_espucd_halpha_uncertainty} in the \apxpepoch\ table were set to zero. The dataset containing these fields are provided to the user at the above url.

\href{https://www.cosmos.esa.int/web/gaia/dr4#knownissues}{Issue with \gspspec\ calibrated abundances in \aprvs\ and \apchem.}   
A processing issue has been found where calibrated abundances remain in the archive even if the raw values have been removed.   The calibrated values should have also been removed.  To ensure that the value is valid, one can either use the flag or run a query by ensuring that the raw value exists. 

\href{https://www.cosmos.esa.int/web/gaia/dr4#knownissues}{Missing emission line sources in the \apemission\ table from \espels.}  
An issue occurred during the \espels\ processing in which the target pre-selection incorrectly rejected some sources. A complementary dataset, produced post-operations within \apsis, is provided to the user with the results from these missing sources.

\subsection{Accompanying data and tools}\label{sec:tools}
\subsubsection{Tools}
A number of tools have been prepared by the \apsis\ team to either help interpret some data products or as more general user functionalities.   The summaries of and the links to these tools  are described here.

\href{https://www.cosmos.esa.int/web/gaia/dr4-extinction-as-function-of-l-b}{\tge\ as a function of $(l,b)$}.\footnote{\tiny {\url{https://www.cosmos.esa.int/web/gaia/dr4-extinction-as-function-of-l-b}}} 
This tool provides access to the total galactic extinction as published in \gdr{4} at user defined coordinates (or a list of coordinates). The maps are available at six different angular resolutions (HEALPix levels 6, 7, 8, 9, 10, and 11). Users may also obtain the uncertainty of the measured extinction as well as other flags associated with the creation of the extinction maps.

\href{https://www.cosmos.esa.int/web/gaia/dr4-diy-optimum-extinction-map}{Do-it-yourself optimal extinction map}.\footnote{\tiny {\url{https://www.cosmos.esa.int/web/gaia/dr4-diy-optimum-extinction-map}}} 
This is a  tool to allow the user to construct an optimum extinction map at any HEALPix level between 6 and 11, for the whole sky or a smaller specified regions, based on the smallest HEALPix with a specified minimum number of extinction tracers.
 
\href{https://www.cosmos.esa.int/web/gaia/dr4-dustapprox-photometric-extinction-conversion-tool}{Extinction conversion tool}.\footnote{\tiny {\url{https://www.cosmos.esa.int/web/gaia/dr4-dustapprox-photometric-extinction-conversion-tool}}} 
This is python package called \fieldName{dustapprox} \citep{dustapprox} that calculates photometric extinction coefficients across various passbands as a function of stellar parameters, $A_0$, and $R_0$.

\href{https://www.cosmos.esa.int/web/gaia/dr4-bolometric-correction-tool}{Bolometric corrections in \gaia\ passbands}.\footnote{\tiny {\url{https://www.cosmos.esa.int/web/gaia/dr4-bolometric-correction-tool}}} This python tool provides bolometric corrections in the  \gdr{4} passbands, as provided and used within \apsis.  The corrections for the \fieldName{passbands_at_release} and \fieldName{passbands_used_in_processing} are provided.

\href{https://www.cosmos.esa.int/web/gaia/dr4-classic-t-tauri-star-probability-estimator }{T-tauri classification tool}.\footnote{\tiny {\url{https://www.cosmos.esa.int/web/gaia/dr4-classic-t-tauri-star-probability-estimator}}}
The \espcs\ BP/RP accretion analysis is designed to estimate the physical properties of accreting T Tauri stars, commonly referred to as Classical T Tauri Stars (CTTSs). However, the model often returns non-zero mass accretion rates for sources that are not known CTTSs. 
This tool allows one to  estimate the probability of the star being a CTTS and can be used in conjunction with \apemission.

\href{https://www.cosmos.esa.int/web/gaia/dr4-self-organising-map-tool}{UCA and OA SOM tool}.\footnote{\tiny \url{https://www.cosmos.esa.int/web/gaia/dr4-self-organising-map-tool}} 
SOMs are used in both the \uca\ and \oa\ modules.
To facilitate the exploration and analysis of these maps, a free-access adaptive visualisation tool, GUASOM--DR4, has been developed. The tool allows users to inspect the structure of the SOMs, explore the distribution of sources across the OA map, and analyse the UCA training maps and their associated spectral prototypes through several domain-oriented visualisations.

\noindent \href{https://www.cosmos.esa.int/web/gaia/dr4-gravlens-xp-spectra-tool}{GaiaGravLensXPy tool}.\footnote{\tiny \url{https://www.cosmos.esa.int/web/gaia/dr4-gravlens-xp-spectra-tool}} 
The GaiaGravLensXPy tool aims to download, extract fields, plot, and sample \linktoegtable{grav_lens_xp_mean_spectrum} (see Sect.~\ref{sec:catalogue-galqso}), either in wavelength space or pseudo-wavelength space. The \linktoegtable{grav_lens_xp_mean_spectrum} tables are produced by the GravLens \bporrp spectra comparison module (CU4 -- extended galaxies) and are similar to those produced by the Apsis \qsoc module, although these are not published for the latter.

\subsection{Auxiliary datasets}
In addition to the tools described above, a number of auxiliary datasets are also available to the community.  These are described in this section.

\noindent \href{https://www.cosmos.esa.int/web/gaia/dr4-sampling-wavelength-used-for-astrophysical-parameter-estimation}{Wavelength sampling}.\footnote{ 
\href{https://www.cosmos.esa.int/web/gaia/dr4-sampling-wavelength-used-for-astrophysical-parameter-estimation}{\tiny{\tt https://www.cosmos.esa.int/web/gaia/dr4-sampling-}}
\href{https://www.cosmos.esa.int/web/gaia/dr4-sampling-wavelength-used-for-astrophysical-parameter-estimation}{\tiny{\tt wavelength-used-for-astrophysical-parameter-estimation}}
}  
This dataset provides the wavelength sampling used in the processing of the BP/RP spectra for the estimation of the APs.

\noindent \href{https://www.cosmos.esa.int/web/gaia/dr4-xp-spectral-simulations-for-astrophysical-parameter-estimation}{Simulations and simulation parameter files}.\footnote{
\href{https://www.cosmos.esa.int/web/gaia/dr4-xp-spectral-simulations-for-astrophysical-parameter-estimation}{\tiny{\tt https://www.cosmos.esa.int/web/gaia/dr4-xp-spectral-}}
\href{https://www.cosmos.esa.int/web/gaia/dr4-xp-spectral-simulations-for-astrophysical-parameter-estimation}{\tiny{\tt simulations-for-astrophysical-parameter-estimation}}}
These datasets contain the spectral simulations corresponding to the \gaia\ BP/RP instrument simulator that were used for AP estimation. 

\noindent \href{https://www.cosmos.esa.int/web/gaia/dr4-grids-of-stellar-fluxes-used-to-derive-astrophysical-parameters}{Grids of stellar fluxes}.\footnote{
\href{https://www.cosmos.esa.int/web/gaia/dr4-grids-of-stellar-fluxes-used-to-derive-astrophysical-parameters}{\tiny{\tt https://www.cosmos.esa.int/web/gaia/dr4-grids-of-stellar-}}
\href{https://www.cosmos.esa.int/web/gaia/dr4-grids-of-stellar-fluxes-used-to-derive-astrophysical-parameters}{\tiny{\tt fluxes-used-to-derive-astrophysical-parameters}}
}
The model grids of stellar surface fluxes (MARCS, PHOENIX etc.) that were used for estimating \teff, \logg, \mh, \azero, \vsini, abundances and radial velocities  from XP and RVS spectra in \gdr{4} and earlier data releases are provided (see \cite{DR4-DPACP-192} for details).

\noindent \href{https://www.cosmos.esa.int/web/gaia/dr4-qsoc-redshift-bias-correction}{\qsoc\ redshift correction}.\footnote{{\tiny \url{https://www.cosmos.esa.int/web/gaia/dr4-qsoc-redshift-bias-correction}}} The quasar redshift correction file aims to correct the biases that are observed in the QSOC redshift predictions from the \qsocandidates\ and \gravlens\  tables. The cause of this issue can be traced back to mismatches between the observed BP/RP spectra and the simulated internally calibrated BP/RP templates used for predicting the redshift.

Training sources.   A number of \apsis\ modules use empirical training, and these datasets are made available to the users.  Two of these are available for querying in the archive: \trainingdsc\ for \dsc\ and \traininguca\ for \uca and \oa, while the \href{https://www.cosmos.esa.int/web/gaia/dr4-training-set-of-model-for-prediction-ucd-teff}{\espucd\ training set}\footnote{{\tiny \url{https://www.cosmos.esa.int/web/gaia/dr4-training-set-of-model-for-prediction-ucd-teff}}} and \href{https://www.cosmos.esa.int/web/gaia/dr4-training-set-for-the-unresolved-galaxy-classifier}{\ugc\ training sources}\footnote{{\tiny \url{https://www.cosmos.esa.int/web/gaia/dr4-training-set-for-the-unresolved-galaxy-classifier}}} are available through the \href{https://www.cosmos.esa.int/web/gaia/dr4-auxiliary-data}{gaia cosmos auxiliary data webpages}.\footnote{{\tiny \url{https://www.cosmos.esa.int/web/gaia/dr4-auxiliary-data}}}

\subsection{Notebooks for using and exploiting astrophysical parameters}\label{sec:notebooks}
A set of Jupyter notebooks have been prepared to train the user in the exploitation of the AP tables.  The notebooks contain short descriptions of the modules and table contents and provide illustrative examples of exploitation of flags and quality information.  Some figures from the \apsis\ papers and online documentation are also reproduced.  The notebooks are available \href{https://www.cosmos.esa.int/web/gaia/dr4-notebooks-for-use-and-exploitation-of-astrophysical-parameters}{on the gaia cosmos webpages}\footnote{
\href{https://www.cosmos.esa.int/web/gaia/dr4-notebooks-for-use-and-exploitation-of-astrophysical-parameters}{\tiny{\tt https://www.cosmos.esa.int/web/gaia/dr4-notebooks-}}
\href{https://www.cosmos.esa.int/web/gaia/dr4-notebooks-for-use-and-exploitation-of-astrophysical-parameters}{\tiny{\tt for-use-and-exploitation-of-astrophysical-parameters}}
} and will also become available through \href{https://datalabs.esa.int/}{ESA DataLabs}.\footnote{{\tiny \url{https://datalabs.esa.int/}}}  Over the next few months, they will also evolve to include more examples, in particular if there is feedback from the community.

\section{\gdrfour\ golden samples }\label{sec:app}

In this section we showcase some example uses of the APs produced by \apsis\ and available through the \gaia\ archive.  We consider solar-like stars, very low mass UCDs and high-mass O and B stars for exploring clusters and associations, and the DIB map.  Figure~\ref{fig:newtge} also illustrates exploitation of the \tge\ results for exploring interstellar dust, while Fig.~\ref{fig:hrdiag-xp} illustrates a very high quality HR diagram using \apxp.
Additional examples are shown in the accompanying paper
on validation \citep{DR4-DPACP-245}.

\subsection{Solar analogues}

Solar analogue candidates are of interest for various astrophysical questions, such as reflection spectra for solar-system objects, or understanding the evolution of our Sun (see e.g. \citet{2014ApJ...790L..23D,2023ApJ...958...57D,2026A&A...707A.260T}).
Using the calibrated stellar parameters from \aprvs, we can refine the selection of solar analogues from \citet{DR3-DPACP-123}. Applying the exact same selection criteria from their Sect.~7.2,
\begin{itemize}
\item \linktoap{gaia_source}{phot_g_mean_mag}$<$16
\item \linktoap{gaia_source}{parallax} / \linktoap{gaia_source}{parallax_error}$>$20
\item $|\linktoap{ap_rvs}{teff_gspspec_calib}-5772|<100$
\item $|\linktoap{ap_rvs}{logg_gspspec_calib}-4.44|<0.25$
\item $|\linktoap{ap_rvs}{mh_gspspec_calib}-0.0|<0.2$
\item $|\linktoap{ap_rvs}{mass_flame_spec}-1.0|<0.05$
\item $|\linktoap{ap_rvs}{radius_flame_spec}-1.0|<0.2$
\end{itemize}
and using the high-quality sample as defined in \citet{DR4-DPACP-265}, we obtained 12\,832 candidates of solar analogues. Figure~\ref{fig:RVS-spectra-solar-analogs} shows the RVS spectra of 1000 randomly selected candidates and compares them to the RVS spectrum of 18~Sco, which is a well-known Solar twin. The overall agreement is excellent and the deviations from the spectrum of 18~Sco are minimal. This demonstrates that the RVS spectra of the candidates are in excellent agreement with the RVS spectrum of a solar twin, thus confirming that the selection of solar-analogue candidates is very reliable.

\begin{figure}
    \centering
    \includegraphics[width=0.9\linewidth]{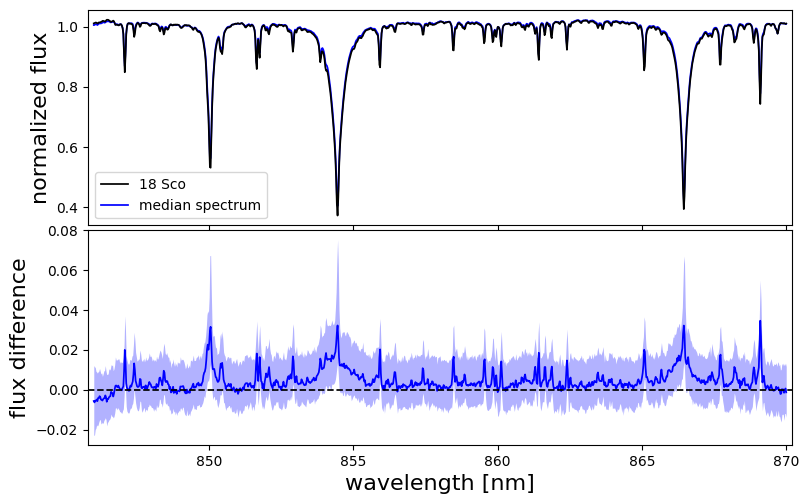}
    \caption{RVS spectra for a random subset of 1000 candidate solar analogues. \textit{Top}: Median RVS spectrum (blue line) and RVS spectrum of the known solar twin 18 Sco (black line). \textit{Bottom}: Flux difference of the 1000 candidates' RVS spectra and the spectrum of 18 Sco, showing the median difference spectrum and the 16th and 84th percentile.}
    \label{fig:RVS-spectra-solar-analogs}
\end{figure}

Performing a similar query using the APs from \gspphot\ only and imposing  $A_G < 0.001$ mag we can estimate the photometric properties of the Sun.  We obtain a median $M_G = 4.65 \pm 0.16$ mag from \gspphot, with median colours $\bpminrp\ = 0.799 \pm 0.018$ mag,  $(\bpmag - G) = 0.310 \pm 0.010$, and $(G-\rpmag) = 0.489 \pm  0.013$.

\subsection{Overdensities associated with open clusters and stellar associations} \label{sec:obstars}
\subsubsection{OB stars tracing the spiral arms}
The spiral arms of the Milky Way galaxy are home to many open clusters.  
As they are of relatively young age, one can expect to find many high-mass main-sequence stars in these regions.  
We select stars with \linktoap{ap_hot}{spectraltype_esphs} = \fieldName{O} or \fieldName{B} that are within
2\,500 pc and with \linktoap{ap_hot}{flags_esphs} = \fieldName{0} or \fieldName{1} to guarantee a higher quality sample.  Figure~\ref{fig:cu8par_apsis_esphs_disk_tgt10k} shows the distribution of these stars  in galactic cartesian coordinates centred on the Sun.  
Overdensities are observed around the expected positions of the spiral arms.

\begin{figure}
\begin{center}
                \includegraphics[width=0.45\textwidth]{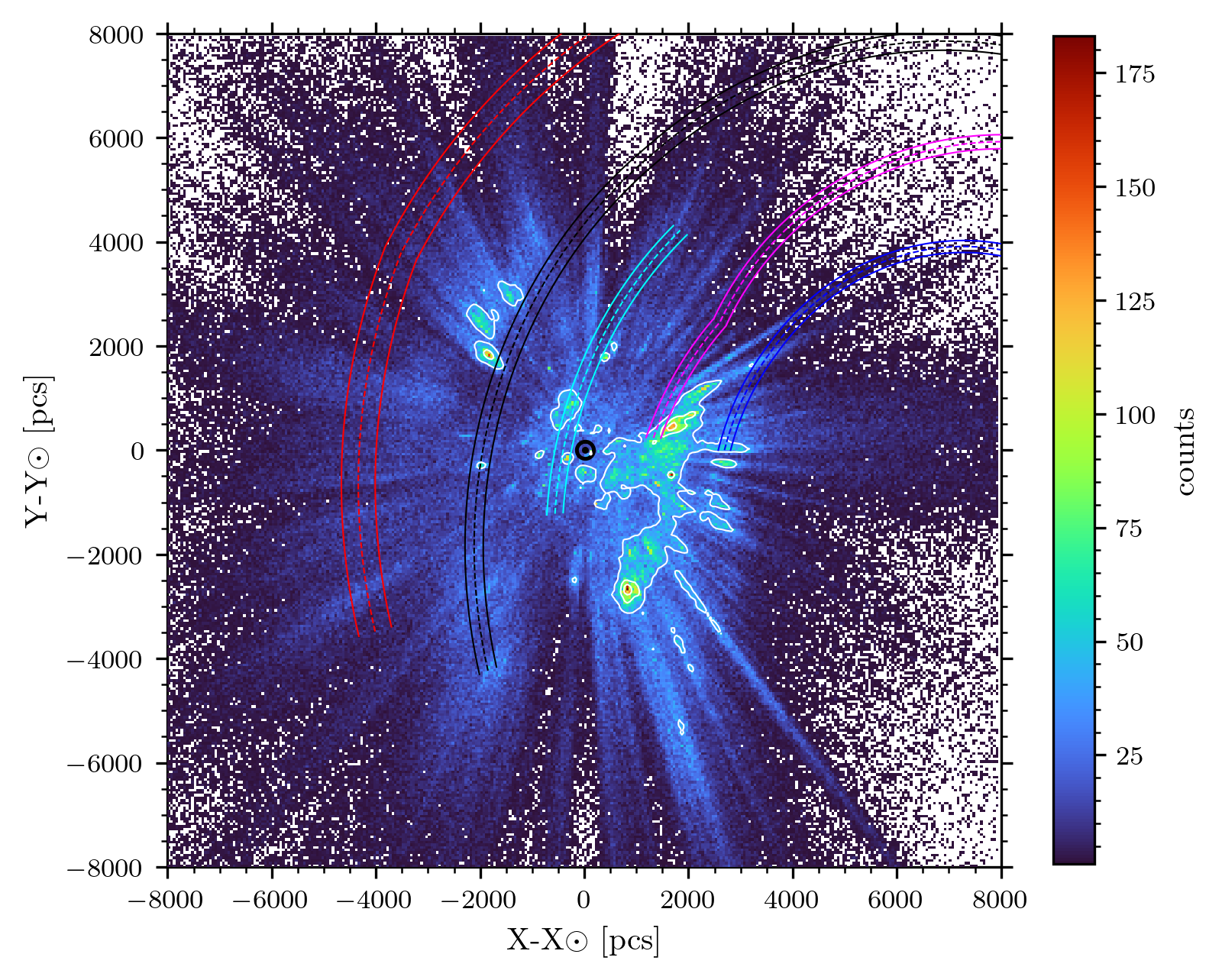}
\end{center}
\caption[Galactic disk distribution of the \esphs targets hotter than 10\,000 K]{Galactic disk distribution of the selected \esphs targets hotter than 10\,000 K (see \secref{sec:obstars}). The spiral arms are represented as coloured curves following the model presented in \citet{2019ApJ...885..131R}, with the same colour-coding.}
\label{fig:cu8par_apsis_esphs_disk_tgt10k}
\end{figure}

\subsubsection{Young UCDs tracing stellar associations}
The \espucd\ module analyses RP spectra to characterise very low mass objects.  The \linktoap{ap_xp}{youthindex_espucd}, with values between 0 and 1,  
can be used to distinguish pre-main-sequence and main-sequence stars.  Values close to 1 indicate very young pre-main-sequence objects, while those close to 0 are objects that are found on the main sequence.  Figure \ref{fig:VPD-young-ucds} shows vector point diagrams of the sources with \fieldName{youthindex_espucd} $p_y \leq 0.2$ on the left and $p_y > 0.2$ on the right in proper motion space.  The left panel shows little structure, while the right panel shows clear overdensities at specific proper motion coordinates that are known stellar associations.   The \linktoap{ap_xp}{youthindex_espucd} is a purely RP-based estimate, entirely independent of kinematical information.

\begin{figure}
    \centering
    \includegraphics[width=\linewidth]{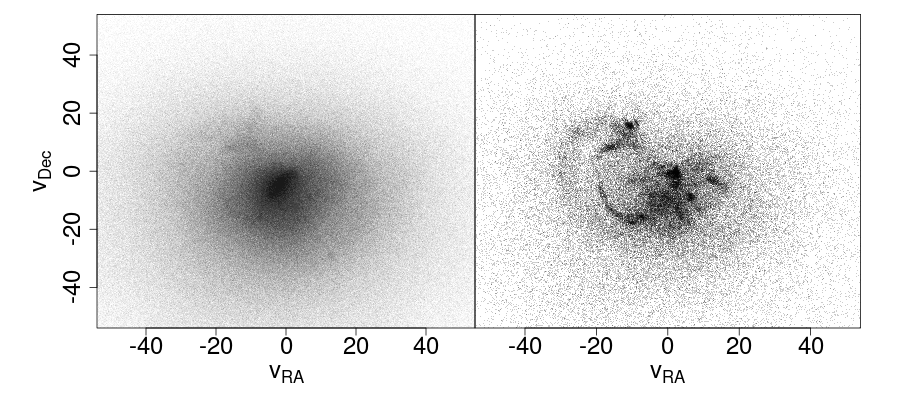}
    \caption{Vector point diagram of the sources with \linktoap{ap_xp}{youthindex_espucd} $y\leq 0.2$ (\textit{left}) and $y > 0.2$ (\textit{right}; sources identified as potentially young according to their RP spectra). The transparency factor used in the right plot is ten times smaller in the left plot. } 
    \label{fig:VPD-young-ucds}
\end{figure}

\subsection{Diffuse interstellar bands in the local interstellar medium}
\label{sec:app-dib}

\dibspec\ analyses RVS spectra to produce stacked interstellar medium spectra and two DIB features parametrisation.  The stacked spectra are produced as a function of galactic latitude, longitude and distance.  
Figure \ref{fig:newdibspec} presents the distribution of the EW of the DIB\,$\lambda$8621 ($EW_{8621}$) in the Galactic plane using the measurements from \gdr{4}.  A comparison plot based on the FPR (34 months of data) is also shown.  One can appreciate the higher resolution and ability to reach further distances.

\begin{figure}
    \centering
    \includegraphics[width=0.9\linewidth]{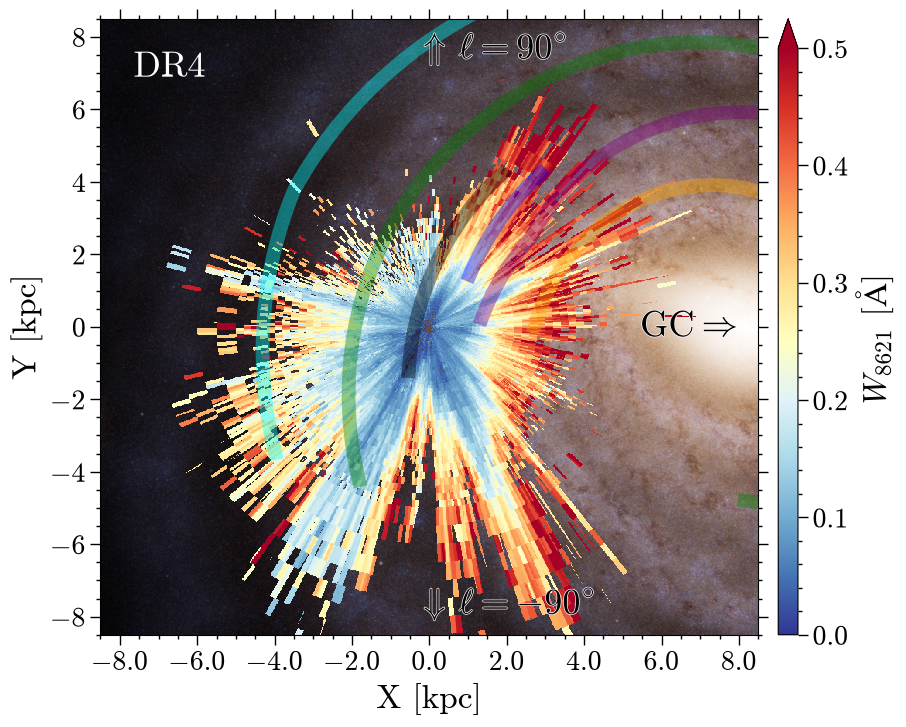}
    \includegraphics[width=0.9\linewidth]{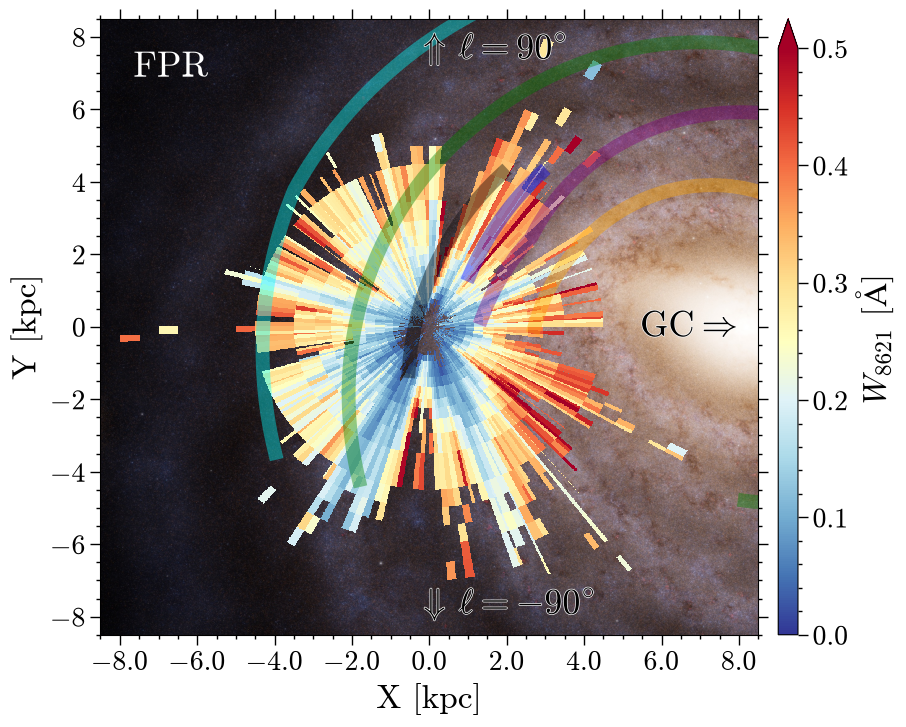}
    \caption{{Face-on views of the spatial distribution of $W_{8621}$ in the Galactic plane, plotted over the Milky
    Way sketch created by Stefan Payne-Wardenaar (ESA/\textit{Gaia}/DPAC). \textit{Top}: Results from \dibspec in \gdr{4}. 
    $W_{8621}$ in each pixel is the mean value taken within $|Z| \leqslant 100$\,pc. 
    \textit{Bottom}: Results from FPR. Some log-periodic spiral arms are also presented
    by coloured lines \citep{2019ApJ...885..131R}. The colour-coding is as follows: Scutum-Centaurus Arm in orange, Sagittarius-Carina
    Arm in purple, Local Arm in black, Perseus Arm in green, Outer Arm
    in cyan, and the spur between the Local and Sagittarius-Carina arms in
    blue. The Galactic centre (GC) is located at (X,Y,Z)= (8.2, 0, 0).}}
    \label{fig:newdibspec}
\end{figure}

\section{Conclusion}\label{sec:conclusions}
We have presented the APs that are available in \gdr{4} produced by 14 modules within the \gaia-DPAC \apsis\ chain.  The APs comprise stellar, interstellar, and extragalactic-based characterisation and are based on the astrometric solution, the mean photometry, and the BP/RP and RVS spectra products provided by \gaia. The results are available in 23 tables in the archive (see Table~\ref{tab:cu8tables}). This paper is accompanied by \citet{DR4-DPACP-245}, which describes the scientific validation.

We gave a brief overview of \apsis, the input data and models in Sect.~\ref{sec:apsis}; described what is new in \gdr{4} compared to \gdr{3} in Sect.~\ref{sec:new}; and then proceeded to describe the contents of the different tables in Sect.~\ref{sec:products}. We gave practical guidelines on the uses of the parameters and provided information related to a number of tools, datasets, and notebooks that have been made available to accompany the results along with relevant links to the online documentation.  
We finished by highlighting some examples of how to exploit the AP tables.

The astrophysical content produced by \apsis\ includes object classifications for 1.8 billion sources, 
stellar parameters derived from XP spectra for one billion sources,
stellar parameters derived from RVS spectra for 36 million sources, 
over ten million candidate quasar and galaxy redshifts, and several additional multi-dimensional products (extinction map, DIB map, SOMs).  
In addition to these classical parameters, there are also 
 340 million spectral type classifications, 20 million sources with activity index, 33 thousand emission line star classifications, 3.3 million sources with chemical abundances, and 1.1 million hot stars with \vsini\ measurements.
 This represents a significant increase from \gdr{3}, in particular for stellar-based characterisation.  
 With such a large catalogue produced on an automatic processing scale, inevitably the quality of the results will vary with signal-to-noise ratio, apparent brightness (and distance), colour, and object type.  
 This unique all-sky catalogue will only be superseded by \gaia\ Data Release 5, which is expected towards the end of 2030.

\begin{acknowledgements}
    We thank the referee for their constructive feedback on the manuscript, including carefully checking all of the figures and tables.
    This work presents results from the European Space Agency (ESA) space mission {\it Gaia}. {\it Gaia} data are processed by the {\it Gaia} Data Processing and Analysis Consortium (DPAC). Funding for the DPAC is provided by national institutions, in particular the institutions participating in the {\it Gaia} Multilateral Agreement (MLA). The {\it Gaia} mission website is \url{https://www.cosmos.esa.int/gaia}. The {\it Gaia} archive website is \url{https://archives.esac.esa.int/gaia}. The detailed list of acknowledgements for the {\it Gaia} mission and data processing can be found in \citet{DR4-DPACP-297} and at \url{https://gea.esac.esa.int/archive/documentation/GDR4/Miscellaneous/sec_acknowl}. Instructions for how to acknowledge the use of {\it Gaia} data are given at \url{https://www.cosmos.esa.int/web/gaia-users/credits}."
    \\
    This research has used NASA's Astrophysics Data System, and the SIMBAD and VizieR catalogue access tool (CDS, Strasbourg, France).
    The data processing and analysis made use of
        matplotlib \citep{Hunter:2007},
        NumPy \citep{harris2020array},
        the IPython package \citep{PER-GRA:2007},
        Vaex \citep{Breddels2018},
        TOPCAT \citep{Taylor2005},
        pyphot (\url{http://github.com/mfouesneau/pyphot}),
        R \citep{RManual},
        Astropy \citep{astropy:2013, astropy:2018},
        CmdStanPy (\url{https://github.com/stan-dev/cmdstanpy}),
        and ArviZ \citep{arviz_2019}.\\
    R.A.\ thanks the German Space Agency DLR for support (grants 50QG1403, 
50QG2102, and 50QG2605) and gratefully acknowledges the financial support provided by the German Federal Ministry of Research, Technology and Space (BMFTR) in the framework of the Knowledge creates perspectives for the region!, for the project StStG – DZA – Aufbauphase: Deutsches Zentrum f\"ur Astrophysik, Gro\ss{}forschungszentrum in der s\"achsischen Lausitz: Aufbauphase 2026, grant number 03WSP1746.
AJL acknowledges in part funding by BELSPO - Policy for Science Program Contract No. P4S/251/Gaia-BRASS.
AJL, LD and YF acknowledges the BELgian Federal Science Policy Office (BELSPO) for the provision of financial support in the framework of the PRODEX Programme of the European Space Agency (ESA) under contract numbers 4000150963, 4000150965, 4000150989, 4000151081. 
AJK and UH acknowledge support by the Swedish National Space Agency (SNSA).
PAP acknowledges financial support from the Agencia Estatal de Investigación (AEI) through the Severo Ochoa Centre of Excellence accreditation awarded to the Instituto de Astrofísica de Canarias, grant CEX2025-001609-S, funded by MICIU/AEI/10.13039/501100011033. Part of this work is supported by the ERC Grant (ERC Advanced Grant ChronoGal, GA 101201412). Funded by the European Union. Views and opinions expressed are however those of the author(s) only and do not necessarily reflect those of the European Union or the  European Research Council Executive Agency (ERCEA). Neither the European Union nor the granting authority can be held responsible for them.
MMO, CDV, DGM, MAG, AUM, RC, AG, LPQ, XPC acknowledge support by MCIN/AEI/10.13039/501100011033 and the European Union FEDER under coordinated grant PID2024-157964OB-C22 and PRE2022-104959 fellowship, and by the Xunta de Galicia and the EU (FEDER Galicia 2021-2027) under grants ED431B 2024/21, ED431B 2026/45 (CIM), and ED431G 2023/01 (CITIC).
TTG and JBH acknowledge support from the Australian Research Council (ARC) through grant "Galactic seismology: a new window on Milky Way's evolution” (ID: DP220103384; CI: Bland-Hawthorn)
CBJ, SJ, and RA acknowledge support from the DLR (German
space agency) via grant 50 QG 2102.
LSB acknowledges support from the Ministerio de Ciencia, Innovación y Universidades (MCIN/AEI/10.13039/501100011033) through grant PID2023-146210NB-I00.
\\
All authors of this paper are of have been an active member of the \gaia\ DPAC/CU8 since September {2022} and have thus contributed to the production and validation of the AP tables in \gdr{4}.  
The following authors provide validated software code or data models within the \apsis\ framework: OLC, LD, SJ, LS, LC, RA, IBV, RD, MF, YF, DG, DH, ACL, ELic, CO, IOS, CPM, YL, PAP, LPQ, ARB, HZ. 
The following authors contribute to the scientific validation and cross-checking of results from \apsis:   
OLC, UH, LD, ALob, ALoc, AJK, RC, NBr, CS, HZ, GK, SzM, CBJ, SJ, LSB, LC, MM, CDV, DGM, MAG, AUM, RC, AG, LPQ, XPC, NCC, EB, ELiv, EU, ARB, AV, HZ, MA, SB, JBH, AC, WC, NCC, CD, ED, TED, MD, AG, AS, RLS, ES, TGG, FT, GT, NN, EP, RSa, MS, ET, JZ. 
The following authors provide models, simulations, training data, outreach material: LD, RS, ACL, AJK, JBH, TTG, SJ, LS, MM, CD, DM, MAG, AUM, RC, AG, LPQ, XPC, GC, YL, FDG, EU, AAA, PdL.
The following authors are part of the data processing centres: AB, FP, NBa, CR, ALor, PGL, JBa.
The following authors are part of the management team: OLC, RS, UH, RA, FP, YF, MF. 

\end{acknowledgements}

\bibliographystyle{aa}
\bibliography{aa63161-26}

\begin{appendix}
\nolinenumbers
\section{Decision tree for CU8 parameters in \fieldName{gaia_source}  }\label{app-gaiasource}

If a source is considered for the consolidated \gaiasource\ table, then parameters are assigned to this source.  Here the decision tree decides on the origin of the \teff, \logg, and \mh\ parameters.   The arrows indicate the direction of the decision tree.  The first decision that is made in Fig.~\ref{fig:decisiontree} is whether the \teff\ is assigned by the variability analysis on RR Lyrae stars.  If the parameters exist, then 'Y' applies and these stellar parameters are assigned to that source in \gaiasource.  If `N' then the next decision is whether the parameters should come from the \espcs\ module and so forth.  The blue diamond stating `Criterion (see text)' refers to a description given in the online documentation.   It is a set of criteria identified by the team to favour \gspspec\ over \gspphot\ based on \gdr{3} results.   Further details are available in \href{\linktodoc/Catalogue_consolidation/chap_cu9cva/sec_cu9cva_coin/ssec_cu9cva_coin_intro.html}{Chapter 18 of the online documentation} \citep{2026gdr4.reptE..18U}.  

\begin{figure}[h!]
    \centering
    \includegraphics[width=1\linewidth]{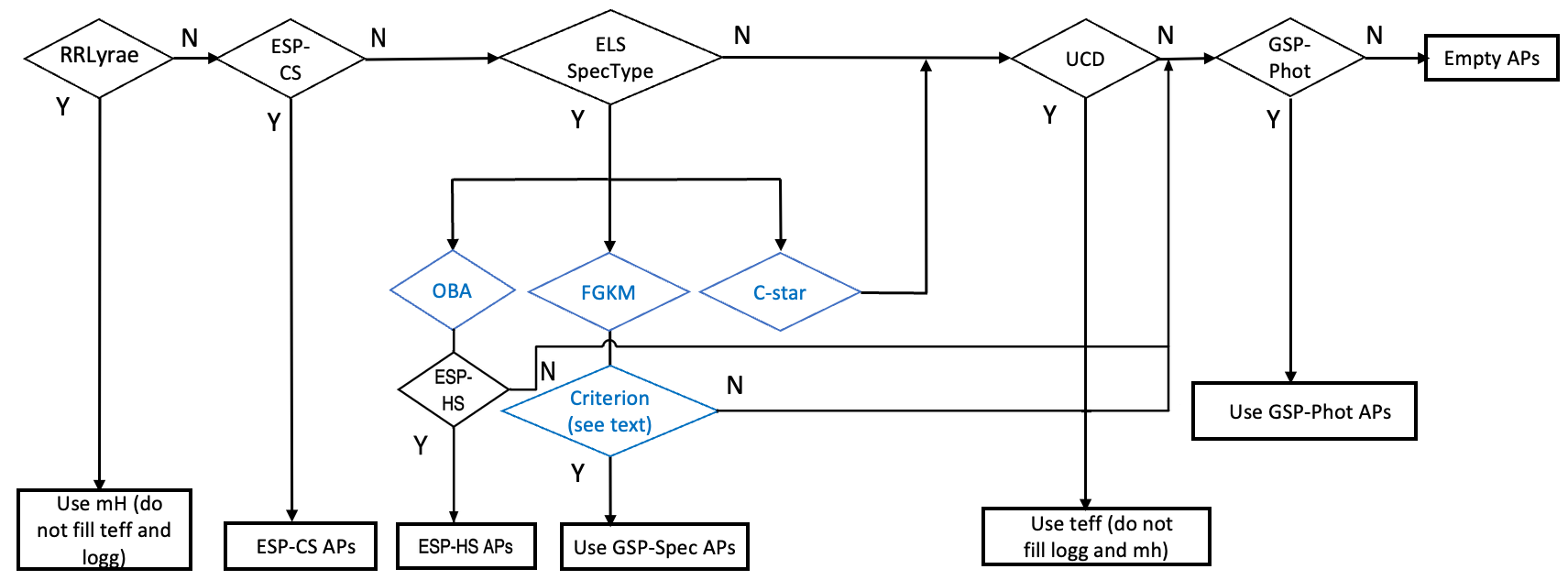}
    \caption{Decision tree for astrophysical parameters in \gaiasource.
    Figure reproduced from the 
    \href{\linktodoc/Catalogue_consolidation/chap_cu9cva/sec_cu9cva_coin/ssec_cu9cva_coin_intro.html\#fig:coin_ap}{online documentation Chapter 18} \citep{2026gdr4.reptE..18U}.}
    \label{fig:decisiontree}
\end{figure}

\section{Overview of module references including technical notes on methodology and validation}\label{sec:appref}

In this section we provide a summary of all of the relevant articles and technical notes, including those related to scientific validation that are available to the user.  

\begin{itemize}
    \item 
A description of each of the individual modules is provided in Chapter 16.3 in the online documentation.  
The accompanying paper on scientific validation is described in \citet{DR4-DPACP-245} with supplementary details available in Chapter 16.4 of the online documentation.

\item The \dsc\ methodology was first presented in \citet{2019MNRAS.490.5615B} by exploiting DR2.  The current methodology is based on the work presented in  \citet{2024A&A...687A.258J}, with the actual \gdr{4} implementation and overview of \gdr{4} results described in \cite{DR4-DPACP-273}.  Details on scientific validation is described in \citet{LL:SJA-003} and \citet{LL:RC-006}.

\item The \gspphot\ module is described in \citet{DR3-DPACP-156}.
Some scientific validation for \gdr{4} is presented in \citet{LL:CS-023}.

\item The \gspspec\ module was first described in \citet{2006MNRAS.370..141R} based on the implementation of \citet{Bijaoui_2010}.   The ANN version is described in \citet{Manteiga2010} and the 
Matisse-Gaugin methodology in \citet{2016A&A...585A..93R}.   
\citet{DR3-DPACP-186} describes the full methodology implemented for \gdr{3}, and \citet{DR4-DPACP-265,LL:PAP-001,LL:PAP-002} describe the results and implemented calibrations in \gdr{4}.
Some scientific validation for \gdr{4} is presented in \citet{LL:CS-023}.

\item The \flame\ methodology is presented in \citet{DR4-DPACP-238}, and \citet{LL:OLC-036} describes calibrations of the mass parameter using \gdr{3} data.  Some scientific validation for \gdr{4} is presented in \citet{LL:CS-023}.

\item The \qsoc\ scientific algorithm is presented in \citet{2018MNRAS.473.1785D}.  Some scientific validation is presented in \citet{LL:RC-006}.

\item The DIB analysis  methodology was first presented in \citet{2021A&A...645A..14Z}.  The application to stacked spectra, \dibspec, is described in \citet{FPR-DPACP-196}.

\item The ESP-ELS methodology and performance in \gdr{4} is described in \citet{DR4-DPACP-239}. 
\item The \esphs\ module results are described in \citet{2024ees..conf...59F}.  Scientific validation is presented in \citet{LL:AJL-006}.
\item The \uca methodology is described in~\citet{2024sais.conf..412P}. 
\item The \oa methodology is described in~\cite{2013A&A...559A...7F}; \citet{FUSTES20131530} and \citet{2018Senso..18.1419D}.

\end{itemize}

\end{appendix}

\end{document}